\documentclass[10pt,journal,letterpaper]{IEEEtran}
\usepackage{amsmath,amssymb,amsfonts,amsthm}
\usepackage{graphicx,cite,url,booktabs,array,tabularx}
\usepackage{enumitem,algorithm,algpseudocode,bm,mathrsfs,stfloats,xr}
\newcommand{\mathbbm}[1]{\mathbf{#1}}
\theoremstyle{plain}
\newtheorem{theorem}{Theorem}

\newtheorem{corollary}{Corollary}
\newtheorem{proposition}{Proposition}
\theoremstyle{definition}
\newtheorem{assumption}{Assumption}

\theoremstyle{remark}

\begin{document}

\title{Equilibrium-Aware Orchestration of Shared XR State over Programmable In-Network and Edge Computing}

\author{Ibrahim Aliyu, Abubakar Isah, Seungmin Oh, Sangwon Oh and Jinsul Kim,~\IEEEmembership{Member,~IEEE}
\thanks{This work was supported in part by the Institute of
Information \& Communications Technology Planning \& Evaluation
(IITP)--ITRC (Information Technology Research Center) grant
funded by the Korea government (MSIT)
(IITP-2026-RS-2024-00437718, 50\%)
and in part by the IITP grant funded by the Korea government
(MSIT) (RS-2025-00345030, Development of digital twin-based
network failure prevention and operation management automation
technology, 50\%).
\textit{Corresponding author: Jinsul Kim
(email: jsworld@jnu.ac.kr).}}%
\thanks{Ibrahim Aliyu, Abubakar Isah, Sangwon Oh, Seungmin Oh and Jinsul Kim are with the
Intelligent Innovation G5-AICT Research Center,
Department of Intelligent Electronics and Computer Engineering,
Chonnam National University, Gwangju 61186,
Republic of Korea.}
}

\maketitle

\begin{abstract}
Multi-user extended reality (XR) generates partially redundant
shared-state updates that can be aggregated through programmable
in-network computing (INC). The benefit of aggregation depends
on where updates converge, the processing overhead, and the
availability of programmable resources. INC execution also
affects the edge workload and residual downlink (DL) deadline.
We consider the joint orchestration of INC and edge resources
under these constraints. We derive the conditions under which
aggregation reduces network-stage latency and formulate
contention among shared entities as an exact-potential game.
We establish finite convergence of strict better responses
and a sufficient condition for context feasibility.
Our approach combines equilibrium coordination and closed-form
edge allocation with asynchronous multi-agent reinforcement
learning for uplink (UL) and DL decisions.
Our numerical results show that equilibrium coordination
avoids context overload where uncoordinated execution
exceeds capacity in $59.96\%$ of slots. Asynchronous control
reduces observed nominal costs, although the improvement
under equilibrium coordination is not statistically significant
after Holm adjustment. Equilibrium coordination provides
unilateral stability but no statistically established cost
advantage over capacity-feasible greedy coordination.
Compared with MEC-only, our approach reduces mean DL energy
by $41.6\%$ while increasing mean end-to-end latency by
$10.4\%$, without a statistically significant cost difference.
\end{abstract}


\begin{figure}[!t]
    \centering
    \includegraphics[width=\columnwidth,
    height=9cm,
    keepaspectratio]{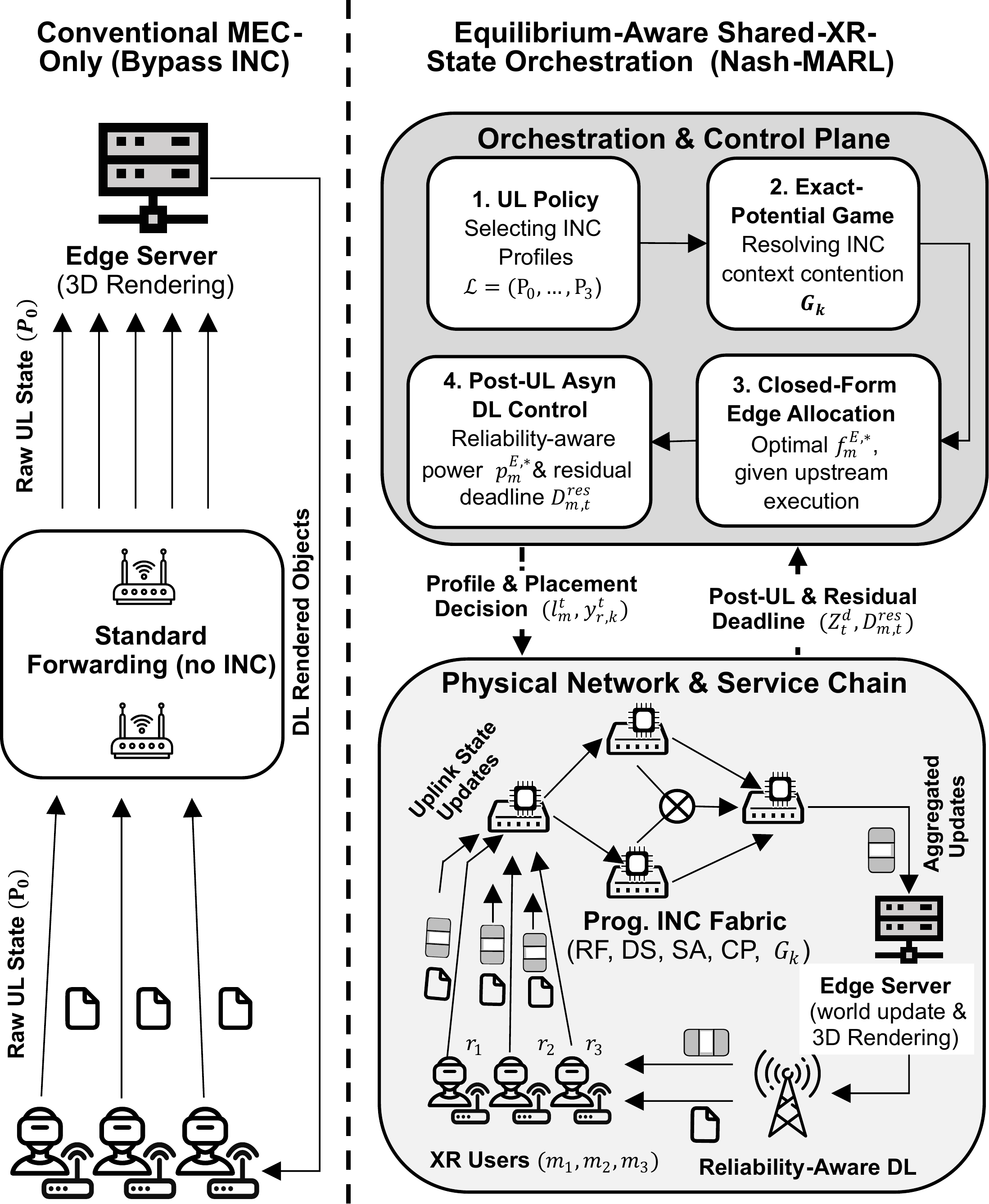}
    \caption{Shared-XR-state orchestration over programmable
    in-network and edge computing.}
    \label{fig:INC-E_arch}
\end{figure}

\section{Introduction}
\label{sec:introduction}

\IEEEPARstart{M}{ulti-user} extended reality (XR) requires
timely state updates and rendering. User devices upload
sensing and interaction data via uplink (UL), while edge servers return
larger, user-specific rendered objects via downlink (DL)
\cite{Yu2023AAHC,Zhao2024HumanCentric}.
When users observe the same entities, their updates may
contain redundant information. Collaborative perception
studies exploit this redundancy through aggregation and
selective information exchange
\cite{Wang2020V2VNet,Hu2022Where2comm,Xu2022V2XViT}.

Programmable in-network computing (INC) can filter, suppress, or
aggregate updates before they reach the edge
\cite{Sapio2021SwitchML,Zhao2023NetRPC,Zeno2022SwiSh}. Its benefit,
however, depends on three coupled conditions. First, compatible
updates must converge at a node supporting the requested functions
\cite{Qiu2024PARING,Luo2024ARO}, and transmission savings must exceed
waiting and processing overhead. Second, individually eligible
entities compete for finite programmable resources
\cite{Lao2021ATP,Xing2026AIRP}. Third, realized INC execution changes
the edge workload and residual DL deadline. The resulting post-uplink
(UL) information becomes available only after the UL processing
decision, motivating sequential control.

Prior work studies programmable aggregation, path-aware processing,
resource sharing, and asynchronous XR control. We examine their
interaction when INC opportunities arise from dynamically shared XR
entities. The objective is to coordinate feasible INC operations
with downstream service cost and deadline reliability. Our framework
uses equilibrium coordination for contention among shared entities, closed-form edge
allocation for fixed upstream execution, and asynchronous learning for
the remaining UL--DL decisions. The contributions are:

\begin{itemize}[leftmargin=*,itemsep=1pt]
\item We distinguish semantic sharing from programmable-path
convergence and derive the aggregation-only latency-benefit condition.
\item We formulate contention among shared entities as an exact-potential game,
establish finite convergence of strict better-response(BR) updates, and separate
terminal capacity feasibility from equilibrium existence.
\item We combine conditionally optimal edge allocation with causal
asynchronous MARL and structured DL execution, reducing the learned
action space without asserting global optimality.
\item We examine the effects of shared-state overlap,
resource scarcity, UL--DL decision timing, and INC
coordination. Our numerical results distinguish the
stability and feasibility properties of equilibrium
coordination from the operating-cost benefits of
asynchronous control.
\end{itemize}

\section{System Model}
\label{sec:system}

\subsection{Network and Shared-XR State Model}
\label{subsec:network_state}

Fig.~\ref{fig:INC-E_arch} illustrates users $\mathcal M=\{1,\ldots,M\}$, a network with nodes
$\mathcal K$ and programmable subset $\mathcal K_{\rm INC}$, and an
edge server. Users send updates through the network for edge
processing. Common observations can produce redundant, temporally
misaligned information
\cite{Wang2020V2VNet,Hu2022Where2comm,Xu2022V2XViT,Yang2023How2comm}.
Let $\mathcal R=\{1,\ldots,R\}$ be the shared entities and
$\mathcal R_m^t\subseteq\mathcal R$ those updated by user $m$ in slot $t$.
Their contributors and 	number of contributing users are
\begin{equation}
\mathcal M_r^t=\{m\in\mathcal M:r\in\mathcal R_m^t\},
\qquad d_r^t=|\mathcal M_r^t|.
\label{eq:entity_sharing}
\end{equation}
Shared and private UL information and payloads satisfy
\begin{align}
\mathcal D_m^{u,t}
&=(\mathcal D_{m,\mathrm{sh}}^{u,t},
\mathcal D_{m,\mathrm{pr}}^{u,t}),
\label{eq:ul_state_decomposition}\\
B_m^{u,t}&=B_{m,\mathrm{sh}}^{u,t}+B_{m,\mathrm{pr}}^{u,t}.
\label{eq:ul_payload}
\end{align}

Semantic sharing yields an INC opportunity only when compatible
updates converge along programmable paths
\cite{Qiu2024PARING,Luo2024ARO}. For prescribed user path
$\mathcal P_m^t$, define
\begin{equation}
\mathcal M_{r,k}^t=\{m\in\mathcal M_r^t:k\in\mathcal P_m^t\},
\quad n_{r,k}^t=|\mathcal M_{r,k}^t|.
\label{eq:path_convergence}
\end{equation}
Let $w_r^t=(d_r^t-1)_+$ and, for $d_r^t\ge2$, let
$\mathcal C_r^t=\mathcal K_{\rm INC}\cap
\bigcap_{m\in\mathcal M_r^t}\mathcal P_m^t$;
otherwise set $\mathcal C_r^t=\varnothing$. The structural metrics are
\begin{equation}
\begin{aligned}
\Omega_{\mathrm{sh}}^t
&=\frac{\sum_{r\in\mathcal R}w_r^t}
{\sum_{r\in\mathcal R}d_r^t},\\
\Gamma_{\mathrm{path}}^t
&=\frac{\sum_{r\in\mathcal R}w_r^t
\mathbbm{1}\{\mathcal C_r^t\ne\varnothing\}}
{\sum_{r\in\mathcal R}w_r^t}.
\end{aligned}
\label{eq:structural_metrics}
\end{equation}
A zero denominator gives a zero ratio. Overlap measures redundant
contributions; convergence measures their fraction sharing a
programmable node. Neither establishes executed aggregation, which
also requires processing eligibility and available resources.

\begin{figure}[!t]
\centering
\includegraphics[width=\columnwidth,
    height=4.5cm,
    keepaspectratio]{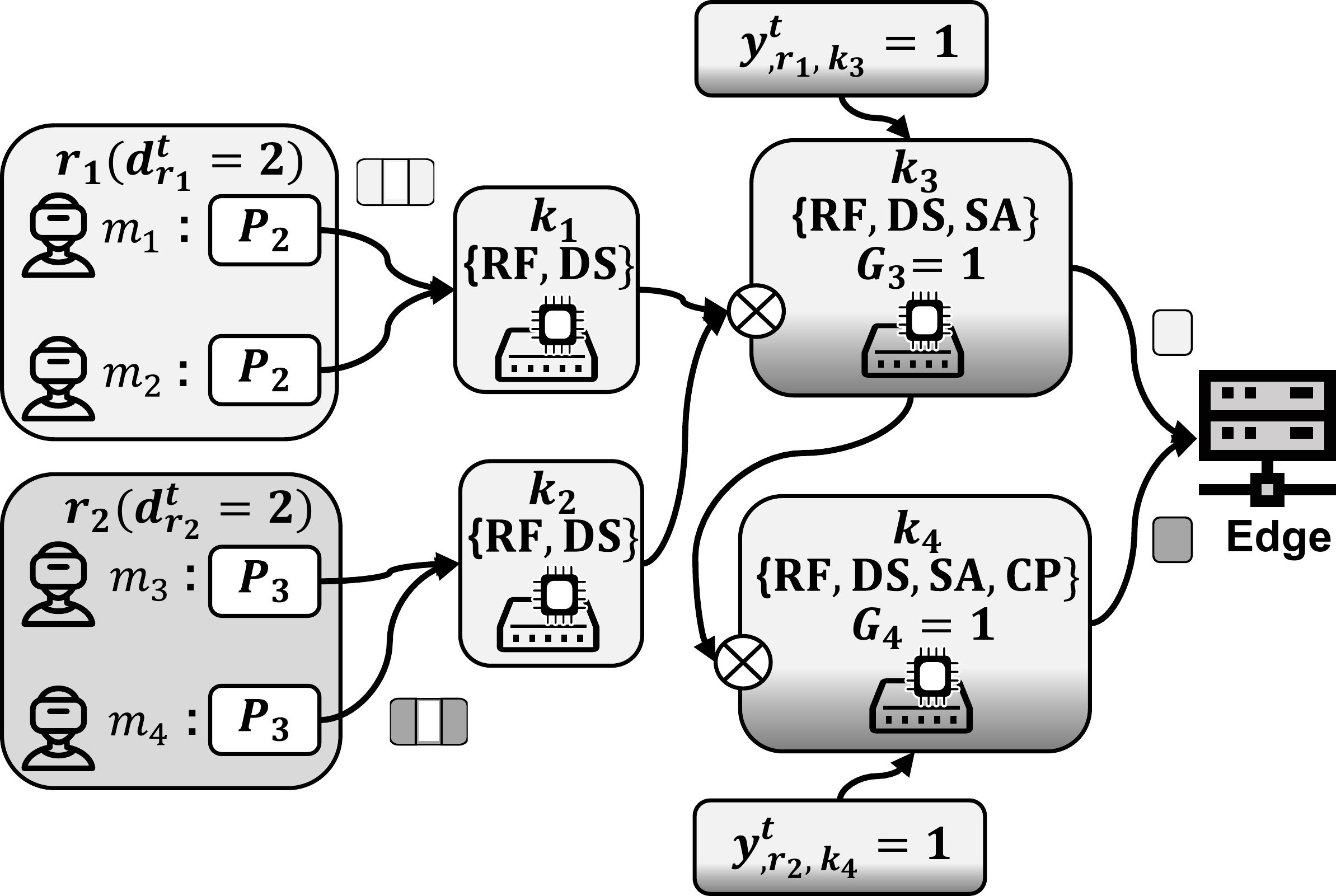}
\caption{Path-constrained INC processing. Profiles
specify admissible functions; convergence and context
capacity constrain placement. Entities $r_1$ and $r_2$
aggregate at $k_3$ and $k_4$, respectively, with
$G_3=G_4=1$.}
\label{fig:inc_processing_model}
\end{figure}

\subsection{Programmable In-Network Processing Model}
\label{subsec:inc_model}

INC nodes execute restricted network-native transformations
\cite{Bosshart2014P4,Nickel2025INCSurvey}, including filtering,
duplicate suppression, aggregation, and lightweight preprocessing
\cite{Sapio2021SwitchML,Zhao2023NetRPC,Zeno2022SwiSh,Xia2024GAIN}.
Let $\mathcal F_k$ contain the functions supported by node
$k\in\mathcal K_{\rm INC}$.

\subsubsection{User-Level INC Processing Profiles}
\label{subsubsec:inc_profiles}

User $m$ requests profile $\ell_m^t\in\mathcal L$, where
\begin{equation}
\mathcal L=\{\mathsf P_0,\mathsf P_1,\mathsf P_2,\mathsf P_3\}.
\label{eq:inc_profile_set}
\end{equation}
The nested function sets are
\begin{equation}
\begin{aligned}
\mathcal F(\mathsf P_0)&=\varnothing,
\quad \mathcal F(\mathsf P_1)=\{\mathrm{RF},\mathrm{DS}\},\\
\mathcal F(\mathsf P_2)&=\mathcal F(\mathsf P_1)\cup\{\mathrm{SA}\},\\
\mathcal F(\mathsf P_3)&=\mathcal F(\mathsf P_2)\cup\{\mathrm{CP}\}.
\end{aligned}
\label{eq:inc_profile_functions}
\end{equation}
RF, DS, SA, and CP denote redundancy filtering, duplicate suppression,
shared-state aggregation, and compact representation or packetization.
These profiles reflect heterogeneous programmable capabilities
\cite{Xing2023Pipeleon,Kim2023ExoPlane}; they specify admissible
transformations, not their execution or placement.

\subsubsection{Entity-Level Eligibility and Path Convergence}
\label{subsubsec:entity_eligibility}

Let $n_{r,k}^{t,\mathrm{SA}}$ count compatible contributors at node $k$
requesting SA-enabled profiles. General eligibility requires
\begin{equation}
\chi_{r,k}^t=\mathbbm{1}\left\{
\begin{aligned}
&n_{r,k}^{t,\mathrm{SA}}\ge2,\quad \mathrm{SA}\in\mathcal F_k,\\
&\text{freshness holds}
\end{aligned}\right\}.
\label{eq:inc_eligibility}
\end{equation}
In the evaluated model, each user updates one entity per slot and
all contributors must request SA and share a programmable node:
\begin{equation}
\chi_{r,k}^{t,\mathrm{eval}}=\mathbbm{1}\left\{
\begin{aligned}
&d_r^t\ge2,\quad n_{r,k}^t=d_r^t,\quad\mathrm{SA}\in\mathcal F_k,\\
&\mathrm{SA}\in\mathcal F(\ell_m^t),
\quad\forall m\in\mathcal M_r^t
\end{aligned}\right\}.
\label{eq:inc_eligibility_eval}
\end{equation}
Generated updates are synchronous within slots; aggregation involving a subset of contributors and many-to-many memberships are not evaluated.
Executed aggregation $y_{r,k}^t\in\{0,1\}$ satisfies
\begin{equation}
y_{r,k}^t\le\chi_{r,k}^t,
\label{eq:inc_eligible_constraint}
\end{equation}
using $\chi_{r,k}^{t,\mathrm{eval}}$ in evaluation.
Fig.~\ref{fig:inc_processing_model} distinguishes requests, eligible
locations, and capacity-feasible execution. Joint capacity and
single-placement constraints are specified below.

\subsection{Communication, In-Network, and Edge Processing Model}
\label{subsec:communication_edge}

The analytical service chain comprises UL transmission, on-path
transformation, edge processing, and DL delivery. Analytical payloads
and delays use bits and seconds; simulation records use bytes and
milliseconds with consistent conversion.

\subsubsection{UL Communication}

For transmit power $p_m^u$, channel gain $h_{m,t}^u$, allocated
bandwidth $W_{m,t}^u$, interference $I_{m,t}^u$, and noise
$\sigma_u^2$, the rate and latency are
\begin{align}
R_{m,t}^u&=W_{m,t}^u\log_2\left(1+
\frac{p_m^uh_{m,t}^u}{I_{m,t}^u+\sigma_u^2}\right),
\label{eq:ul_rate}\\
T_{m,t}^u&=\frac{B_m^{u,t}}{R_{m,t}^u}.
\label{eq:ul_latency}
\end{align}

\subsubsection{In-Network Processing and Forwarding}

The executed transformations produce edge-bound payload
\begin{equation}
B_{m,t}^E=B_{m,t}^{\mathrm{pr}}+B_{m,t}^{\mathrm{sh},E},
\label{eq:edge_payload}
\end{equation}
where the terms denote private traffic after any profile-specific
compression and transformed shared traffic. Aggregation does not
combine private payloads. The analytical INC and forwarding delays are
\begin{align}
T_{m,t}^{\mathrm{INC}}&=T_{m,t}^{\mathrm{wait}}+T_{m,t}^{\mathrm{proc}},
\label{eq:inc_latency}\\
T_{m,t}^{\mathrm{fwd}}&=\Lambda B_{m,t}^E,
\label{eq:forwarding_latency}
\end{align}
with $T_{m,t}^{\mathrm{INC}}=0$ when no operation is realized.
The forwarding coefficient $\Lambda$ has units of s/bit.
Traffic savings must compensate for INC overhead
(Section~\ref{subsec:inc_benefit}).

\subsubsection{Edge Processing}

The workload and edge latency are
\begin{align}
L_{m,t}^E&=L_0+\xi B_{m,t}^E,
\label{eq:edge_workload}\\
T_{m,t}^E&=\frac{L_{m,t}^E}{f_{m,t}^E},
\qquad \sum_{m\in\mathcal M}f_{m,t}^E\le F^E,
\label{eq:edge_processing}
\end{align}
where $L_0$ is payload-independent demand, $\xi$ converts payload to
workload, and $F^E$ is total edge capacity. Rendering produces a
user-specific DL payload $B_m^d$ fixed by the workload configuration.

\subsubsection{DL Communication}

With equal bandwidth $W^d/M$, channel gain $h_{m,t}^d$, noise
$\sigma_d^2$, and executed power $p_{m,t}^E$, the achievable DL rate is
\begin{equation}
R_{m,t}^{d}
=
\frac{W^{d}}{M}
\log_2
\left(
1+
\frac{p_{m,t}^{E}h_{m,t}^{d}}
     {\sigma_d^2}
\right),
\label{eq:dl_rate}
\end{equation}
The corresponding transmission latency and energy are
\begin{equation}
T_{m,t}^{d}
=
\frac{B_m^{d}}{R_{m,t}^{d}},
\qquad
E_{m,t}^{d}
=
p_{m,t}^{E}T_{m,t}^{d}.
\label{eq:dl_latency_energy}
\end{equation}
The allocated DL powers satisfy the shared BS power budget
\begin{equation}
\sum_{m\in\mathcal M}p_{m,t}^{E}
\le P_{\mathrm{BS}}^{\max}.
\label{eq:bs_power_budget}
\end{equation}

\subsection{End-to-End Latency, Reliability, and Operating Cost}
\label{subsec:e2e_cost}

For latency-sensitive edge-assisted XR~\cite{Zhou2026MAR}, the
pre-DL latency, E2E latency, and residual deadline are
\begin{align}
T_{m,t}^{\mathrm{preDL}}
&=T_{m,t}^u+T_{m,t}^{\mathrm{INC}}+T_{m,t}^{\mathrm{fwd}}+T_{m,t}^E,
\label{eq:predl_latency}\\
T_{m,t}^{\mathrm{e2e}}&=T_{m,t}^{\mathrm{preDL}}+T_{m,t}^d,
\label{eq:e2e_latency}\\
D_{m,t}^{\mathrm{res}}&=T_m^{\max}-T_{m,t}^{\mathrm{preDL}}.
\label{eq:residual_deadline}
\end{align}
Thus, DL feasibility depends on the realized upstream outcome.
The long-run user-slot deadline-violation probability is
\begin{equation}
P_{\mathrm{viol}}
\triangleq
\limsup_{T\rightarrow\infty}\frac{1}{MT}
\sum_{t=1}^T\sum_{m\in\mathcal M}
\mathbb E\!\left[
\mathbbm{1}\{T_{m,t}^{\mathrm{e2e}}>T_m^{\max}\}
\right].
\label{eq:reliability_constraint}
\end{equation}
We impose $P_{\mathrm{viol}}\leq\epsilon$ as a separate
feasibility constraint \cite{Achiam2017CPO}. We define the operating cost as a weighted sum of
normalized E2E latency and DL energy consumption:
\begin{equation}
C_t^{\mathrm{op}}=\frac1M\sum_{m\in\mathcal M}
\left[\frac{T_{m,t}^{\mathrm{e2e}}}{T_m^{\max}}
+\lambda_E\frac{E_{m,t}^d}{E_{\mathrm{ref}}}\right],
\label{eq:operating_cost}
\end{equation}
where $E_{\mathrm{ref}}>0$ and $\lambda_E\ge0$.

\subsection{Joint Orchestration Problem}
\label{sec:problem}

Let $\mathbf a_t^u\equiv\boldsymbol\ell_t$ denote
user-level profile requests, $\mathbf y_t=\{y_{r,k}^t\}$
entity-level INC execution, $\mathbf f_t^E$ edge-resource
allocation, and $\mathbf p_t^E$ executed DL powers.
We formulate the joint orchestration problem as
\begin{subequations}
\label{prob:joint}
\begin{align}
\mathbf P_0:\quad
\underset{
\{\mathbf a_t^{u},\mathbf y_t,
\mathbf f_t^{E},\mathbf p_t^{E}\}_{t\ge1}
}{\operatorname{minimize}}
\quad &
\limsup_{T\rightarrow\infty}
\frac{1}{T}
\sum_{t=1}^{T}
\mathbb E[C_t^{\mathrm{op}}]
\label{prob:joint_obj}
\\
\mathrm{subject~to}\quad
&
a_{m,t}^{u}\in\mathcal L,
\quad \forall m,t,
\label{prob:ul_profile}
\\
&
y_{r,k}^{t}\le \chi_{r,k}^{t},
\quad \forall r,k,t,
\label{prob:inc_eligibility}
\\
&
\sum_{r\in\mathcal R}y_{r,k}^{t}
\le G_k,
\quad \forall k,t,
\label{prob:inc_capacity}
\\
&
y_{r,k}^{t}\in\{0,1\},
\quad \forall r,k,t,
\label{prob:inc_binary}
\\
&
\sum_{k\in\mathcal K_{\rm INC}}y_{r,k}^{t}
\le 1,
\quad \forall r,t,
\label{prob:single_placement}
\\
&
f_{m,t}^{E}\ge0,\quad
\sum_{m\in\mathcal M}f_{m,t}^{E}
\le F^{E},
\notag\\
&\hspace{25mm}\forall m,t,
\label{prob:edge_capacity}
\\
&
p_{m,t}^{E}\ge0,\quad
\sum_{m\in\mathcal M}p_{m,t}^{E}
\le P_{\mathrm{BS}}^{\max},
\notag\\
&\hspace{25mm}\forall m,t,
\label{prob:dl_power}
\\
&
P_{\mathrm{viol}}\leq\epsilon.
\label{prob:reliability}
\end{align}
\end{subequations}

Constraints \eqref{prob:ul_profile}--%
\eqref{prob:inc_binary} enforce profile admissibility,
INC eligibility, context capacity, and binary execution.
Constraint~\eqref{prob:single_placement} permits at most
one aggregation node per entity per slot, while
\eqref{prob:edge_capacity}--\eqref{prob:reliability}
enforce edge and DL resource budgets and long-run
deadline reliability.

The resulting formulation captures the joint effects
of INC processing eligibility, programmable-resource
contention, and sequential UL--DL information on
end-to-end service performance. We first establish the computational complexity of
$\mathbf P_0$ and then exploit the structure
of its constituent decisions.

\begin{theorem}
\label{thm:joint_complexity}
Under latest-state aggregation with equal output
attribution for forwarding and edge processing,
$\mathbf P_0$ is NP-hard for heterogeneous
payloads, even with one INC node.
\end{theorem}

\begin{proof}
We reduce from \textsc{Subset Sum}
\cite{Karp1972Reducibility}. Given positive
integers $v_1,\ldots,v_R$ and target $b$,
construct $M=2R$ users in disjoint two-user
entities, one INC node with $G_1=R$, and
a common aggregation overhead. Write
$y_r=y_{r,1}^t$ and suppress the slot index.

The polynomial payload construction gives
each contributor to entity $r$ the workload
$L_m^E(y_r)=(u_r-v_ry_r)^2$, where $u_r>v_r$.
Let $z=\sum_r v_ry_r$ and $S=2\sum_r u_r$.
Optimal edge allocation yields total processing
latency $(S-2z)^2/F^E$, while the same
construction produces a net upstream increment
$\kappa z$, with $\kappa F^E=4(S-2b)$.

The optimized DL contribution is independent
of $\mathbf y$, and the combined allocations
satisfy a common deadline
$T_m^{\max}=T^{\max}$ for every selection.
Completing the square gives
\begin{equation}
\begin{aligned}
C_{\min}^{\mathrm{op}}(\mathbf y)
&=C_\star+\zeta(z-b)^2,\\
\zeta&=\frac{4}{F^E M T^{\max}}>0,
\end{aligned}
\label{eq:hardness_cost_identity}
\end{equation}
where $C_\star$ is independent of $\mathbf y$.
The threshold $C_\star$ is attainable exactly
when $\sum_r v_ry_r=b$; otherwise, integrality
implies a slotwise gap of at least $\zeta$.
Repeating the deterministic instance preserves
this gap under randomization and time sharing,
establishing hardness of the long-run problem.
\end{proof}

This worst-case result concerns the heterogeneous
analytical model, not necessarily the homogeneous-payload simulation settings. The proposed structured
controller does not claim global optimality.

\section{Equilibrium-Aware Shared-State Orchestration}
\label{sec:solution}

The problem $\mathbf P_0$ involves decisions with
distinct physical and mathematical structures.
We exploit these structures to derive a closed-form
edge-resource allocation for fixed upstream execution
\cite{Boyd2004Convex} and address contention among
shared entities through an exact-potential game.
The remaining UL--DL decisions are handled through
asynchronous MARL according to the information
available at each decision stage.

\subsection{INC Benefit and Placement Conditions}

\label{subsec:inc_benefit}

We first characterize the conditions under which
INC processing reduces latency and how aggregation
placement affects its benefit. Related studies examine
aggregation placement and routing under network
and resource constraints
\cite{Qiu2024PARING,Ji2024OnlineINA}.

Consider shared entity $r$ whose updates converge at programmable node
$k$. Let $B_{r,k}^{\mathrm{in},t}$ be its aggregate input traffic and
\begin{equation}
    B_{r,k}^{\mathrm{out},t}
    =
    \eta_{r,k}^t B_{r,k}^{\mathrm{in},t},
    \qquad 0<\eta_{r,k}^t\le1,
\end{equation}
the traffic after INC processing. Define
\begin{equation}
    \Lambda_k^t
    =
    \sum_{(i,j)\in\mathcal P_{k\rightarrow0}}
    \frac{1}{R_{ij}^t},
\end{equation}
where $\mathcal P_{k\rightarrow0}$ is the downstream path from $k$ to
the MEC. The corresponding delays without and with INC processing are
\begin{align}
    T_{r,k}^{0,t}
    &=
    B_{r,k}^{\mathrm{in},t}\Lambda_k^t,\\
    T_{r,k}^{1,t}
    &=
    T_{r,k}^{\mathrm{wait},t}
    +T_{r,k}^{\mathrm{proc},t}
    +\eta_{r,k}^tB_{r,k}^{\mathrm{in},t}\Lambda_k^t .
\end{align}

\begin{proposition}
\label{prop:inc_benefit}
INC processing at node $k$ reduces the network-stage latency of entity $r$ if and only if
\begin{equation}
(1-\eta_{r,k}^t)B_{r,k}^{\mathrm{in},t}\Lambda_k^t
> T_{r,k}^{\mathrm{wait},t} + T_{r,k}^{\mathrm{proc},t} 
\label{eq:inc_benefit}
\end{equation}
\end{proposition}

\begin{proof}
The result follows directly from $T_{r,k}^{1,t}<T_{r,k}^{0,t}$.
\end{proof}

Proposition~\ref{prop:inc_benefit} characterizes
the tradeoff between transmission savings and
INC overhead. The benefit depends on traffic
convergence, transformation efficiency, and
the remaining downstream path
\cite{Qiu2024PARING,Luo2024ARO,Ji2024OnlineINA}.
For positive waiting-plus-processing overhead,
define the INC Benefit Ratio (IBR) as
\begin{equation}
\mathrm{IBR}_{r,k}^t
=
\frac{(1-\eta_{r,k}^t)
B_{r,k}^{\mathrm{in},t}\Lambda_k^t}
{T_{r,k}^{\mathrm{wait},t}
+T_{r,k}^{\mathrm{proc},t}}.
\label{eq:ibr_definition}
\end{equation}
INC processing reduces network-stage latency when
$\mathrm{IBR}>1$, with $\mathrm{IBR}=1$ defining
the analytical break-even boundary.

For latest-state aggregation of $n_{r,k}^t$ equal-size updates of size
$b_r$, $B_{r,k}^{\mathrm{in},t}=n_{r,k}^tb_r$ and
$\eta_{r,k}^t\simeq1/n_{r,k}^t$. Hence
\begin{equation}
(n_{r,k}^t-1)b_r\Lambda_k^t
>
T_{r,k}^{\mathrm{wait},t}
+
T_{r,k}^{\mathrm{proc},t}.
\label{eq:fanin_benefit}
\end{equation}
Consequently, the opportunity for INC aggregation increases with
\emph{shared-state convergence}, rather than with the number of users
alone.

The location of the aggregation point is equally important. Consider
two feasible nodes $k$ and $h$ on a common downstream path, with $k$
upstream of $h$ and $\Lambda_k^t>\Lambda_h^t$. For equal aggregation
efficiency, processing at $k$ is preferable to processing at $h$ iff
\begin{equation}
\Delta T_{kh}^{\mathrm{ovh},t}
<
(1-\eta_r^t)B_r^{\mathrm{in},t}
(\Lambda_k^t-\Lambda_h^t),
\label{eq:placement_condition}
\end{equation}
where
\begin{equation}
\Delta T_{kh}^{\mathrm{ovh},t}
=
T_{r,k}^{\mathrm{wait},t}+T_{r,k}^{\mathrm{proc},t}
-
T_{r,h}^{\mathrm{wait},t}-T_{r,h}^{\mathrm{proc},t}.
\end{equation}

Hence, earlier aggregation is beneficial only if the
additional downstream traffic saving exceeds its
additional processing overhead. Related placement
and routing formulations also exploit the remaining
network topology and resource constraints
\cite{Luo2024ARO,Luo2026AROPlus}.

\subsection{Optimal Edge-Resource Allocation}
\label{subsec:render_solution}

For fixed upstream execution, the weighted
edge-processing subproblem is
\begin{equation}
\begin{aligned}
\mathbf P_E:\quad
\min_{\mathbf f_t^E}\quad&
\sum_{m\in\mathcal M}
\beta_m\frac{L_{m,t}^E}{f_{m,t}^E}\\
\mathrm{s.t.}\quad&
\sum_{m\in\mathcal M}f_{m,t}^E\le F^E,
\quad f_{m,t}^E>0,
\end{aligned}
\label{eq:render_problem}
\end{equation}
where $\beta_m>0$ is the rendering-latency
weight and $L_{m,t}^E>0$ is the
edge-processing workload.

\begin{theorem}
\label{thm:gpu_allocation}
For $F^E>0$, $\beta_m>0$, and
$L_{m,t}^E>0$, problem $\mathbf P_E$
is strictly convex and admits the
unique solution
\begin{equation}
f_{m,t}^{E,\star}
=
F^E
\frac{\sqrt{\beta_m L_{m,t}^E}}
{\displaystyle\sum_{j\in\mathcal M}
\sqrt{\beta_j L_{j,t}^E}}.
\label{eq:gpu_solution}
\end{equation}
\end{theorem}

\begin{proof}
The objective is strictly convex since
\begin{equation}
\frac{\partial^2}{\partial(f_{m,t}^E)^2}
\left(
\frac{\beta_m L_{m,t}^E}{f_{m,t}^E}
\right)
=
\frac{2\beta_m L_{m,t}^E}
{(f_{m,t}^E)^3}>0.
\end{equation}
The KKT stationarity condition gives
\begin{equation}
-\frac{\beta_m L_{m,t}^E}
{(f_{m,t}^E)^2}+\nu_t=0,
\end{equation}
where $\nu_t$ is the capacity multiplier.
Thus,
$f_{m,t}^E=
\sqrt{\beta_m L_{m,t}^E/\nu_t}$.
Since the objective decreases with
$f_{m,t}^E$, the capacity constraint is
active. Substitution into
$\sum_m f_{m,t}^E=F^E$
yields \eqref{eq:gpu_solution}.
\end{proof}

With $\beta_m\propto 1/T_m^{\max}$, the common
deadline yields uniform weights.
Theorem~\ref{thm:gpu_allocation} thus provides
a conditionally optimal allocation that removes
edge-resource decisions from learning, without
implying global optimality.

\subsection{Entity-Centric INC Orchestration Game}
\label{subsec:inc_game}

For fixed deployment and UL decisions, define
\begin{equation}
\mathcal G_{\mathrm{INC}}^t
=
\big(\mathcal R_{\mathrm{act}}^t,
\{\mathcal S_r^t\},\{J_r^t\}\big),
\end{equation}
where each entity $r$ selects
$s_r\in\mathcal S_r^t$, comprising eligible
placements and the no-aggregation strategy
$\mathsf{NO\_AGG}$. Each strategy set is finite
and nonempty. We suppress slot index $t$
where unambiguous.

For shared resources $a\in\mathcal A$, define
\begin{equation}
L_a(\mathbf s)=\sum_r\ell_{ra}(s_r),
\end{equation}
with aggregate cost $H_a(L_a)$. At INC node $k$,
\begin{equation}
H_k(L_k)=H_k^0(L_k;\alpha_k)
+\rho\Psi_k(L_k,G_k),
\label{eq:calibrated_inc_penalty}
\end{equation}
where $H_k^0$ is the base resource cost,
$\Psi_k$ penalizes context overload,
and $\rho>0$ is calibrated before execution.
Each aggregation occupies one context at
one node; $\mathsf{NO\_AGG}$ occupies none.

The private configuration cost is
\begin{equation}
b_r(s_r)=C_r^{\mathrm{path}}(s_r)
+C_r^{\mathrm{proc}}(s_r)
+C_r^{\mathrm{wait}}(s_r)
-G_r^{\mathrm{tr}}(s_r).
\end{equation}

Following marginal-contribution cost sharing
\cite{Marden2013DWG,Gopalakrishnan2014CostSharing},
the cost of entity $r$ is
\begin{equation}
J_r(\mathbf s)
=b_r(s_r)+\sum_{a\in\mathcal A}
\Delta_rH_a(\mathbf s),
\label{eq:entity_cost}
\end{equation}
where
\(\Delta_rH_a(\mathbf s)
=H_a(L_a(\mathbf s))
-H_a(L_a(\mathbf s_{-r}))
\)
is the marginal resource cost attributable to
entity $r$, with $\mathbf s_{-r}$ denoting the
strategies of all other entities.

\begin{theorem}
\label{thm:exact_potential}
The game $\mathcal G_{\mathrm{INC}}^t$
is an exact-potential game with
\begin{equation}
\Phi(\mathbf s)=\sum_r b_r(s_r)
+\sum_{a\in\mathcal A}H_a(L_a(\mathbf s)).
\label{eq:potential_function}
\end{equation}
For every unilateral deviation $s_r\to s_r'$,
\begin{equation}
\begin{aligned}
&J_r(s_r',\mathbf s_{-r})
-J_r(s_r,\mathbf s_{-r})\\
&=\Phi(s_r',\mathbf s_{-r})
-\Phi(s_r,\mathbf s_{-r}).
\end{aligned}
\label{eq:potential_identity}
\end{equation}
\end{theorem}

\begin{proof}
For fixed $\mathbf s_{-r}$, the marginal
resource-cost terms independent of $s_r$
cancel. The remaining cost difference equals
the change in \eqref{eq:potential_function},
establishing \eqref{eq:potential_identity}.
\end{proof}

By the finite exact-potential game property
\cite{MondererShapley1996}, we obtain:

\begin{corollary}
\label{cor:pne}
The game $\mathcal G_{\mathrm{INC}}^t$
admits at least one pure Nash equilibrium (PNE).
\end{corollary}

\subsection{Convergence of INC Orchestration}
\label{subsec:inc_convergence}

Under sequential strict better-response (BR)
updates, an entity changes its strategy only if
\begin{equation}
J_r(\mathbf s^{q+1})<J_r(\mathbf s^q).
\end{equation}

\begin{theorem}
\label{thm:finite_convergence}
Every maximal sequence of sequential strict BR
updates terminates finitely at a PNE.
\end{theorem}

\begin{proof}
By \eqref{eq:potential_identity}, each strict
BR decreases $\Phi$. Since the joint strategy
space is finite, cycling is impossible.
Termination with no profitable unilateral
deviation therefore yields a PNE
\cite{MondererShapley1996}.
\end{proof}

Let $\Delta_{\min}>0$ be the smallest positive
potential decrease over admissible strict BR
transitions. When such transitions exist,
\begin{equation}
N_{\mathrm{BR}}\le
\frac{\Phi_{\max}-\Phi_{\min}}
{\Delta_{\min}}.
\label{eq:br_bound}
\end{equation}

\begin{proposition}[Terminal context feasibility]
\label{prop:terminal_inc_feasibility}
Let
\[
\Phi_0(\mathbf s)=\Phi(\mathbf s)
-\rho\sum_k\Psi_k(L_k(\mathbf s),G_k).
\]
For each overloaded profile--entity pair
$(\mathbf s,r)\in\mathcal V$, let $k(r)$
be the overloaded node occupied by $r$,
and let $\mathbf s^{r\to0}$ replace its
strategy by $\mathsf{NO\_AGG}$. Define
\begin{align}
D&=\max_{\mathcal V}
[\Phi_0(\mathbf s^{r\to0})
-\Phi_0(\mathbf s)]_+,
\nonumber\\
\delta&=\min_{\mathcal V}
\big[
\Psi_{k(r)}(L_{k(r)},G_{k(r)})
\nonumber\\
&\hspace{14mm}
-\Psi_{k(r)}(L_{k(r)}-1,G_{k(r)})
\big].
\label{eq:feasibility_penalty_margin}
\end{align}
If $\mathcal V\ne\varnothing$, $\delta>0$,
and $\rho\delta>D$, every PNE satisfies
$L_k\le G_k$ for all $k$.
\end{proposition}

\begin{proof}
Suppose a PNE overloads node $k$.
Switching an assigned entity to
$\mathsf{NO\_AGG}$ gives
\begin{equation}
\Phi(\mathbf s^{r\to0})-\Phi(\mathbf s)
\le D-\rho\delta<0,
\end{equation}
contradicting the PNE condition by
\eqref{eq:potential_identity}.
\end{proof}

Thus, strict BR converges to a PNE,
while the penalty condition separately
ensures terminal context feasibility.
Intermediate profiles may remain overloaded.
For termination tolerance $\tau$, the
sufficient margin becomes
$\rho\delta>D+\tau$.
Neither property establishes global
optimality of the E2E operating cost.

\subsection{Causal Asynchronous MDP Reformulation}
\label{subsec:causal_amdp}

Multi-agent actor--critic and cooperative policy-gradient
methods provide established approaches to distributed
decision-making \cite{Lowe2017MADDPG,Yu2022MAPPO}.
Here, the UL and DL decisions are separated not only
by their action spaces, but also by the physical execution
of the intervening INC and edge processing stages.
 At the UL phase of slot $t$, policy $\pi_u$ observes
$X_t^u$ and selects
\begin{equation}
\mathbf a_t^u
=
(a_{1,t}^u,\ldots,a_{M,t}^u)
\equiv
\boldsymbol{\ell}_t,
\qquad
a_{m,t}^u\equiv\ell_m^t\in\mathcal L,
\label{eq:joint_ul_action}
\end{equation}
where $\ell_m^t$ is the user-level INC processing profile defined in
Section~\ref{subsubsec:inc_profiles}. Thus, $\mathbf a_t^u$ specifies
the programmable processing requested for the users' UL updates rather
than a direct assignment of programmable nodes or contexts.

Given $\mathbf a_t^u$, the corresponding entity-level processing
opportunities enter the orchestration game developed in
Section~\ref{subsec:inc_game}. Sequential strict better responses
produce an equilibrium execution profile
\begin{equation}
\mathbf s_t^\star
\in
\operatorname{PNE}
\!\left(
\mathcal G_{\mathrm{INC}}^t(\mathbf a_t^u)
\right),
\label{eq:pne_execution_profile}
\end{equation}
which determines the realized entity-level INC execution
$\mathbf y_t^\star$ and, consequently, the traffic presented to the
edge. Given the resulting edge workload, the edge resources are
allocated according to the closed-form solution
$\mathbf f_t^{E,\star}$ derived in
Section~\ref{subsec:render_solution}.

The DL actor observes the realized workload, pre-DL latency, and residual
deadline in $X_t^d$. Physical execution additionally retains the same-slot
baseline protected set $S_t^0$, giving $Z_t^d=(X_t^d,S_t^0)$.
The resulting decision ordering is
\begin{equation}
X_t^u
\rightarrow
\mathbf a_t^u
\rightarrow
X_t^d
\rightarrow
\mathbf a_t^d
\rightarrow
X_{t+1}^u,
\label{eq:causal_chain}
\end{equation}
where the arrows indicate sequential dependence between successive
state and action variables. Specifically,
\begin{align}
\mathbf a_t^u
&\sim \pi_u(\cdot\mid X_t^u),
\label{eq:ul_policy_relation}\\
Z_t^d
&=
\mathcal T_u
\left(
X_t^u,\mathbf a_t^u;\xi_t^u
\right),
\label{eq:ul_phase_transition}\\
\mathbf a_t^d
&\sim \pi_d(\cdot\mid X_t^d),
\label{eq:dl_policy_relation}\\
X_{t+1}^u
&=
\mathcal T_d
\left(
Z_t^d,\mathbf a_t^d;\xi_t^d
\right),
\label{eq:dl_phase_transition}
\end{align}
where $\xi_t^u$ and $\xi_t^d$ collect the exogenous randomness associated
with the corresponding phases. The composite transition $\mathcal T_u$
subsumes entity-level reconciliation, equilibrium INC execution, the
resulting traffic transformation, and closed-form edge-resource
allocation. These operations are therefore structured components of the
environment transition rather than additional learned actions.

This ordering differs from a synchronous formulation in which UL and DL
decisions are selected from the same pre-execution state. In particular,
$X_t^d$ is an endogenous consequence of the UL profile requests, their
equilibrium realization under programmable-resource contention, and the
resulting INC and edge processing. Consequently, the information
contained in $X_t^d$, including the realized residual deadline, is not
available when $\mathbf a_t^u$ is selected. This extends the asynchronous UL--DL control principle
in \cite{Yu2023AAHC} by accounting for the effects of
INC execution on subsequent DL decisions.

\begin{assumption}[Phase-state sufficiency]
\label{ass:markov}
For fixed deployment, the post-UL execution
state $Z_t^d=(X_t^d,S_t^0)$ depends on the
history only through $(X_t^u,\mathbf a_t^u)$.
The next UL-state distribution depends on
the history only through
$(Z_t^d,\mathbf a_t^d)$.
Any other persistent execution state must be represented or recoverable.
\end{assumption}

\begin{proposition}
\label{prop:factorization}
Under Assumption~\ref{ass:markov},
the phase transitions are characterized by
\begin{equation}
\begin{gathered}
P_u(Z_t^d\mid X_t^u,\mathbf a_t^u),\\
P_d(X_{t+1}^u\mid Z_t^d,\mathbf a_t^d).
\end{gathered}
\label{eq:phase_kernels}
\end{equation}
The within-slot trajectory factorizes as
\begin{align}
&P(Z_t^d,\mathbf a_t^d,X_{t+1}^u
\mid X_t^u,\mathbf a_t^u)
\nonumber\\
&=P_u(Z_t^d\mid X_t^u,\mathbf a_t^u)
\nonumber\\
&\quad\times\pi_d(\mathbf a_t^d\mid X_t^d)
P_d(X_{t+1}^u\mid Z_t^d,\mathbf a_t^d).
\label{eq:causal_factorization}
\end{align}
\end{proposition}

\begin{proof}
The UL action determines the distribution
of $Z_t^d$, after which the DL policy selects
$\mathbf a_t^d$ from $X_t^d$. Applying the
chain rule and Assumption~\ref{ass:markov}
gives \eqref{eq:causal_factorization}.
\end{proof}

To represent the alternating process as a conventional MDP, introduce
the phase variable $\varphi_q\in\{u,d\}$ and define the phase-augmented
state
\begin{equation}
S_q=
\begin{cases}
(u,X_t^u),&q=2t-1,\\
(d,Z_t^d),&q=2t,
\end{cases}
\label{eq:phase_augmented_state}
\end{equation}
with phase-dependent learned action space
\begin{equation}
\mathcal A(S_q)
=
\begin{cases}
\displaystyle\prod_{m=1}^{M}\mathcal L,
& \varphi_q=u,\\[2mm]
\mathcal A_d(X_t^d),
& \varphi_q=d.
\end{cases}
\label{eq:phase_action_space}
\end{equation}

\begin{theorem}
\label{thm:amdp}
Under the state-sufficiency assumption, the alternating UL--DL process
admits an equivalent phase-augmented MDP representation on

\begin{equation}
\mathcal S_A
=
(\{u\}\times\mathcal X_u)
\cup
(\{d\}\times\mathcal Z_d),
\label{eq:phase_state_space}
\end{equation}

with deterministic phase evolution $u\rightarrow d\rightarrow u$. The implemented observation-restricted
stationary policy class is parameterized by
$\boldsymbol\pi=(\pi_u,\pi_d)$, where
$\pi_u$ observes $X_t^u$ and $\pi_d$
observes $X_t^d$, while physical DL
execution may additionally use $S_t^0$.
\end{theorem}

\begin{proof}
Proposition~\ref{prop:factorization} establishes the required
phase-conditioned Markov structure. Since the phase determines the
observable state space and admissible learned action space, restricting
a stationary policy on $\mathcal S_A$ to the two disjoint phase-state
subsets, with the DL policy restricted to $X_t^d$, yields
$(\pi_u,\pi_d)$. Conversely, the pair
$(\pi_u,\pi_d)$ defines a stationary policy on $\mathcal S_A$.
\end{proof}

\subsubsection{Learned policies and physical execution}
\label{subsec:controller_implementation}

Algorithm~\ref{alg:nash_marl} uses parameter-shared UL
and DL actors with separate centralized critics.
The UL actor samples processing profiles from a masked
categorical distribution, while the DL actor generates
continuous allocation variables. Deterministic
entity-aware reconciliation accepts a profile
modification only if it increases realized aggregation
and reduces normalized pre-DL latency.
INC execution and \eqref{eq:gpu_solution} then
determine the DL state.

The DL actor outputs are used to construct a power
proposal $\widetilde{\mathbf p}_t$ based on the
required powers. Given the residual deadlines,
$P_{\rm REL}$ adjusts the proposal to satisfy the
BS power budget and the required-power thresholds
of a selected feasible protected set.
The continuity guard $G_{\rm CONT}$ attempts to
retain the same-slot baseline protected set $S_t^0$
identified before UL reconciliation. If this set
is infeasible, the allocation returned by
$P_{\rm REL}$ is used. Protection is conditional
on the feasibility of the selected set.

Training uses on-policy PPO with phase-specific
advantages and a reliability dual variable.
Rollouts retain sampled actions and their log
probabilities, while rewards are computed from
the resulting physical execution. The raw return
is $r_t^u+r_t^d=-C_t^{\mathrm{op}}$, with the
reliability adjustment included separately in
the training targets. We evaluate the policies
obtained after 200 training updates using
UL categorical modes and DL Gaussian means.

\subsubsection{Computational Complexity}

For the evaluated one-entity-per-user model, let $M$, $R$, and $K$ denote the numbers of
users, active shared entities, and INC nodes,
respectively. Each entity has at most
$A\leq K+1$ strategies, including
$\mathsf{NO\_AGG}$. Let $S_{\rm BR}$ denote
the number of better-response sweeps.
Since each candidate cost evaluation
requires $O(R+K)$ operations, the
structural-stage complexity is
\begin{equation}
\mathcal C_{\rm pre}
=
O\left(
C_\rho+(M+R)K+
S_{\rm BR}RA(R+K)
\right),
\label{eq:complexity_inc}
\end{equation}
where $C_\rho$ is the penalty-calibration
cost.

Under the stated candidate-enumeration implementation, entity-aware
UL reconciliation performs $O(1+MR)$ structural executions. For hidden dimension $h$ and
$I$ DL required-power iterations, the
per-slot complexity is bounded by
\begin{equation}
\mathcal C_{\rm slot}
=
O\left(
(1+MR)\mathcal C_{\rm pre}
+Mh^2+M(I+\log M)
\right).
\label{eq:complexity_slot}
\end{equation}

With $N_{\rm upd}$ PPO updates, rollout
horizon $H$, $E$ PPO epochs, and $C$
critic repeats, training requires
\begin{equation}
\mathcal C_{\rm train}
=
O\left(
N_{\rm upd}H
[\mathcal C_{\rm slot}
+E(1+C)Mh^2]
\right).
\label{eq:complexity_training}
\end{equation}

Closed-form edge allocation requires
$O(M)$ operations. Although strict
better-response dynamics converge
finitely, the strategy space contains
up to $A^R$ profiles; hence polynomial
worst-case convergence is not guaranteed.

\begin{algorithm}[!t]
\caption{Equilibrium-Aware Asynchronous Nash-MARL}
\label{alg:nash_marl}
\small
\begin{algorithmic}[1]
\State Initialize $\pi_u,\pi_d,V_u,V_d,\mu$.
\For{$q=1,\ldots,N_{\rm upd}$}
    \State $\mathcal B_u,\mathcal B_d\gets\varnothing$.
    \For{$t=1,\ldots,H$}
        \State $\mathbf a_t^u\sim
        \pi_u(\cdot\mid X_t^u)$ (masked).
        \State Reconcile $\mathbf a_t^u$;
        compute $\mathbf s_t^\star$ by strict BR.
        \State Execute INC;
        obtain $\mathbf f_t^{E,\star}$
        via \eqref{eq:gpu_solution}.
        \State Observe $X_t^d$;
        sample $\mathbf a_t^d\sim
        \pi_d(\cdot\mid X_t^d)$.
        \State Form guided proposal $\widetilde{\mathbf p}_t$.
        \State $\mathbf p_t^E\gets G_{\rm CONT}
        (P_{\rm REL}(\widetilde{\mathbf p}_t;Z_t^d);
        Z_t^d)$.
        \State Execute DL; observe
        $r_t^u,r_t^d,v_t,X_{t+1}^u$.
        \State Append phase transitions to
        $\mathcal B_u,\mathcal B_d$.
    \EndFor
    \State Compute phase-specific GAE
    and reliability-adjusted targets.
    \State Update $\pi_u,\pi_d,V_u,V_d$
    by clipped PPO; update $\mu$.
\EndFor
\State \Return $\pi_u,\pi_d$ and execution operators.
\end{algorithmic}
\end{algorithm}

\section{Numerical Results and Discussion}
\label{sec:numerical}

We investigate how shared-state opportunities and resource
constraints affect the benefits of INC, and examine the
respective roles of equilibrium coordination and asynchronous
UL--DL control in service performance.

\subsection{Simulation Setup and Benchmark Policies}
\label{subsec:eval_setup}

We evaluate the framework under varying shared-state
overlap, path convergence, channel realizations,
and fixed-quality rendering workloads. Table~\ref{tab:notation_parameters} summarizes the
simulation and training parameters. Unless otherwise stated, we consider 12 XR users,
five programmable INC nodes with two processing
contexts per node, a target shared-state overlap
of 0.5, a target path convergence of 0.6, and a
BS power budget of 30~W. Each user generates 125 bytes of shared-state
information and 75 bytes of private information
per slot. The nominal DL payload corresponds to
a traffic rate of 30~Mbps at 60 frames/s. The simulator estimates UL latency from the input
payload size and includes INC waiting and processing
times in entity-level forwarding costs.
Profile $\mathsf P_3$ additionally compresses
private payloads.

\textit{Benchmark policies:}
We consider four deterministic benchmarks that share
common physical models, matched workloads, and deterministic
DL allocation. These benchmarks are adaptations
motivated by prior work rather than reproductions
of the cited algorithms.
\begin{itemize}[leftmargin=*,itemsep=1pt,topsep=2pt]
\item \textbf{MEC-only:} All users request $\mathsf P_0$,
bypassing INC processing
\cite{Yu2023AAHC,Zhao2024HumanCentric}.
\item \textbf{Static-INC:} Users request processing
profiles according to a fixed feasible rule
\cite{Sapio2021SwitchML,Zeno2022SwiSh}.
\item \textbf{Max-IBR:} Users request the highest
mask-admissible profile
\cite{Qiu2024PARING,Luo2024ARO}; this rule does not
globally maximize the analytical IBR.
\item \textbf{AADO:} A heuristic selects the UL
configuration with the lowest computed operating cost
among four prescribed candidates
\cite{Feng2025Metaverse,Zhao2024HumanCentric}.
\end{itemize}

\textit{Timing and coordination variants:}
We independently train four controllers to examine
the effects of UL--DL decision timing and INC
coordination, as summarized in
Table~\ref{tab:controller_variants}.
The synchronous controllers select both learned actions
from pre-UL observations, whereas the asynchronous
controllers use post-UL information for the DL decision.
All four use realized post-UL quantities for physical
DL execution and protection.

\begin{table}[!t]
\centering
\caption{Timing and Coordination Variants}
\label{tab:controller_variants}
\footnotesize
\setlength{\tabcolsep}{4pt}
\renewcommand{\arraystretch}{1.1}
\begin{tabular}{lll}
\hline
\textbf{Controller} &
\textbf{DL observation} &
\textbf{INC coordination}\\
\hline
Nash-MARL           & Post-UL & Equilibrium\\
Sync-EQ             & Pre-UL  & Equilibrium\\
Async-Greedy        & Post-UL & Feasible greedy\\
Sync-Greedy         & Pre-UL  & Feasible greedy\\
\hline
\end{tabular}
\end{table}

\textit{Component interventions:}
We modify individual components of the trained
Nash-MARL controller without retraining to examine
INC contention, UL profile selection, and DL
execution sensitivity.

\textit{Evaluation evaluation:}
The nominal comparison uses five independent seeds
and 5,000 matched slots per seed under common random
numbers \cite{YangNelson1991CRN}. Cost comparisons use
paired seed means and unadjusted two-sided 95\% $t$
confidence intervals (CIs), unless otherwise stated.
We estimate $P_{\mathrm{viol}}$ in
\eqref{eq:reliability_constraint} by the fraction
of user-slot deadline violations averaged across
seeds, denoted by $\widehat P_{\mathrm{viol}}$.
We report empirical violation probabilities as
percentages. Settings with
$\widehat P_{\mathrm{viol}}>\epsilon$
are classified as reliability-infeasible.
Empirical compliance does not establish long-run
reliability.

\begin{table}[!t]
\centering
\caption{Simulation and Training Parameters}
\label{tab:notation_parameters}
\renewcommand{\arraystretch}{1.06}
\setlength{\tabcolsep}{2.5pt}
\footnotesize
\begin{tabularx}{\columnwidth}{l X l}
\hline
\textbf{Symbol} &
\textbf{Parameter} &
\textbf{Value} \\
\hline

\multicolumn{3}{l}{
\textit{System and workload parameters}}\\

$M$ & Number of XR users & 12 (nom.); 2--40 \\

$|\mathcal R|$ & Configured XR entities & 8 \\

$\Omega_{\rm sh}$ & Target shared-state overlap &
0.2, 0.4, 0.6, 0.8 \\

$\Gamma_{\rm path}$ & Target path convergence &
0.3, 0.6, 0.9 \\

$B_{m,\rm sh}^{u,t}$ & Shared UL payload & 125 bytes \\

$B_{m,\rm pr}^{u,t}$ & Private UL payload & 75 bytes \\

$B_m^d$ & Rendered DL payload & 62.5 kB (nom.) \\

$\alpha_d$ & DL payload factor & 0.5, 1, 2 \\

$T_m^{\max}$ & E2E deadline & 20 ms \\

\hline
\multicolumn{3}{l}{
\textit{INC and edge resources}}\\

$|\mathcal K_{\rm INC}|$ & Programmable INC nodes & 5 \\

$G_k$ & Contexts per INC node & 1, 2, 4 \\

$|\mathcal L|$ & INC processing profiles & 4 \\

$\omega_r$ & Freshness horizon & 40 ms \\

$T_{\rm wait}^{\rm INC}$ & Aggregation waiting time &
0.025 ms \\

$T_{\rm proc}^{\rm INC}$ & INC processing time &
0.05 ms \\

$\Lambda_{\rm full}$ & Full-path forwarding coefficient &
$5\times10^{-4}$ ms/byte \\

$\eta_{\rm CP}$ & Compression ratio & 0.8 \\

$L_0$ & Fixed edge workload &
$2\times10^7$ cycles \\

$\xi$ & Payload-to-workload coefficient &
2,500 cycles/byte \\

$F^E$ & Equivalent edge capacity &
30 Gcycles/s \\

\hline
\multicolumn{3}{l}{
\textit{DL communication and reliability}}\\

$W^d$ & DL bandwidth & 100 MHz \\

$f_c$ & Carrier frequency & 3.5 GHz \\

$R_m^{d,\rm req}$ & Nominal DL traffic rate & 30 Mbps \\

$P_{\rm BS}^{\max}$ & BS transmit-power budget &
15, 30, 45 W \\

$d_m$ & User distance & 20--140 m \\

$n_{\rm PL}$ & Path-loss exponent & 3.5 \\

$\sigma_{\rm sh}$ & Shadowing standard deviation & 4 dB \\

$N_0$ & Thermal noise density & $-174$ dBm/Hz \\

$F_{\rm NF}$ & UE noise figure & 7 dB \\

$\epsilon$ & Deadline-violation limit & 0.01 \\

\hline
\multicolumn{3}{l}{
\textit{Operating cost and PPO training}}\\

$\lambda_E$ & DL energy weight & 0.10 \\

$E_{\rm ref}$ & Reference energy & 10 mJ \\

$\gamma_{\rm slot}$ & Slot-level discount factor & 0.99 \\

$\gamma_{\rm phase}$ & Phase-level discount factor &
$\sqrt{0.99}$ \\

$\lambda_{\rm GAE}$ & GAE parameter & 0.95 \\

$H$ & Rollout horizon (slots) & 64 \\

$N_{\rm upd}$ & Training updates per seed & 200 \\

$N_{\rm PPO}$ & PPO epochs per update & 6 \\

$|\mathcal B|$ & Minibatch size (slots) & 32 \\

$N_{\rm critic}$ & Critic repeats & 4 \\

$\eta_{\rm actor}$ & Actor learning rate &
$3\times10^{-4}$ \\

$\eta_{\rm critic}$ & Critic learning rate &
$10^{-3}$ \\

$d_{\rm hid}$ & Network hidden dimension & 128 \\

$\varepsilon_{\rm clip}$ & PPO clipping parameter & 0.20 \\

\hline
\end{tabularx}
\end{table}

\subsection{Shared-State INC Opportunity and Service Cost}
\label{subsec:inc_operating_region}

We evaluate the controllers without retraining over
shared-state overlap targets
$\Omega_{\mathrm{sh}}\in\{0.2,0.4,0.6,0.8\}$ and
path convergence targets
$\Gamma_{\mathrm{path}}\in\{0.3,0.6,0.9\}$,
using five seeds and 500 matched slots per seed and
setting. The realized path convergence remains close
to its target, while the realized overlap values are
approximately 0.333, 0.417, 0.583, and 0.833,
respectively.

\begin{figure}[!t]
\centering
\includegraphics[width=\columnwidth,
    height=5cm,
    keepaspectratio]
{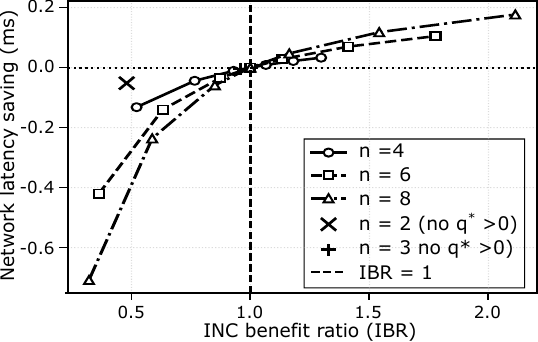}
\caption{Analytical INC latency benefit under varying
aggregation fan-in. Positive network-stage latency
savings correspond to $\mathrm{IBR}>1$, with
$\mathrm{IBR}=1$ defining the break-even boundary.}
\label{fig:ibr_frontier}
\end{figure}

For transmission savings of $0.048(n-1)$~ms,
processing delay of 0.1~ms, and waiting delay of
$40q$~ms ($q\geq0$), \eqref{eq:ibr_definition}
gives break-even waiting times of 0.044, 0.140,
and 0.236~ms for fan-ins $n=4,6,8$, respectively.
For $n=2,3$, aggregation provides no latency benefit
at nonnegative waiting times.
Fig.~\ref{fig:ibr_frontier} illustrates the analytical
aggregation-benefit condition rather than an
empirical E2E threshold.

To examine how the policies exploit shared-state
opportunities, we measure shared-payload byte reduction
as
\begin{equation}
G_{\mathrm{B},a,s,t}
=100\frac{B^{\mathrm{in}}_{a,s,t}
-B^{\mathrm{out}}_{a,s,t}}
{B^{\mathrm{in}}_{a,s,t}},
\label{eq:structural_byte_reduction}
\end{equation}
for policy $a$, seed $s$, and slot $t$.
The reported values are averaged over slots and
then across seeds, without weighting bytes by
hop count.

\begin{figure}[!t]
\centering
\includegraphics[width=\columnwidth,
    height=10cm,
    keepaspectratio]
{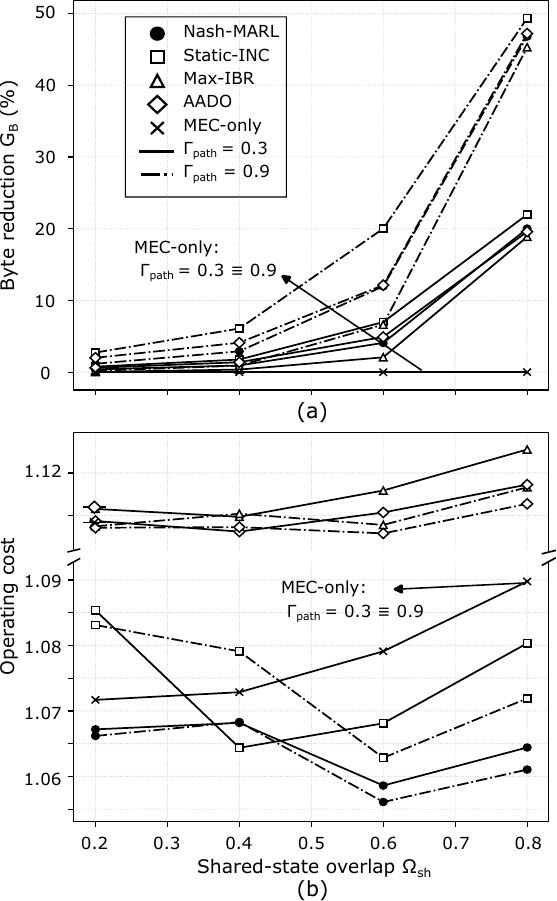}
\caption{Effect of shared-state overlap and path
convergence on (a) shared-payload byte reduction
and (b) operating cost. Results are averaged over
five seeds with 500 matched slots per seed and
setting.}
\label{fig:structural_policy_comparison}
\end{figure}

Fig.~\ref{fig:structural_policy_comparison} shows
the byte reduction and operating cost for
$\Gamma_{\mathrm{path}}\in\{0.3,0.9\}$.
Across all twelve settings, Static-INC achieves
greater mean byte reduction, whereas Nash-MARL
has the lowest observed operating cost in ten.
Static-INC has lower cost at
$\Omega_{\mathrm{sh}}=0.4$ with
$\Gamma_{\mathrm{path}}\in\{0.3,0.6\}$.
However, all twelve paired Static-INC--Nash-MARL
95\% CIs include zero.

At $(\Omega_{\mathrm{sh}},\Gamma_{\mathrm{path}})
=(0.8,0.9)$, Static-INC removes more bytes
(49.33\% versus 46.79\%) but incurs a higher
operating cost (1.07191 versus 1.06104).
Thus, greater traffic reduction does not necessarily
lead to lower operating cost.

\subsection{Nominal End-to-End Performance}
\label{subsec:e2e_performance}

Table~\ref{tab:e2e_comparison} shows mean cost reductions
of 5.01\% and 5.34\% relative to AADO and Max-IBR.
The paired baseline-minus-Nash-MARL 95\% CIs are
$[0.0169,0.0946]$ and $[0.0199,0.0994]$; the corresponding
MEC-only and Static-INC intervals,
$[-0.0435,0.0422]$ and $[-0.0420,0.0422]$, include zero.
These four comparisons use unadjusted confidence
intervals and are separate from the timing and
coordination comparisons.

Relative to MEC-only, Nash-MARL reduces mean DL energy by
41.6\% (20.98 to 12.25~mJ) while increasing E2E latency by
10.4\% (16.95 to 18.71~ms), with greater across-seed
variability. The absence of a statistically significant
operating-cost difference is specific to the evaluated
configuration and energy weight $\lambda_E=0.10$.
The choice between these operating points therefore depends
on the relative importance of latency and energy consumption.

\begin{table*}[t]
\centering
\caption{Nominal End-to-End Performance}
\label{tab:e2e_comparison}
\renewcommand{\arraystretch}{1.12}
\setlength{\tabcolsep}{5pt}
\footnotesize
\begin{tabular}{lcccc}
\hline
Policy &
$\overline C^{\mathrm{op}}$ &
$T^{\mathrm{e2e}}$ (ms) &
$E^{d}$ (mJ) &
$\widehat P_{\mathrm{viol}}$ (\%) \\
\hline
MEC-only
& $1.0574 \pm 0.0070$
& $16.95 \pm 0.10$
& $20.98 \pm 0.18$
& $0.465 \pm 0.040$ \\

Static-INC
& $1.0581 \pm 0.0056$
& $16.96 \pm 0.08$
& $20.99 \pm 0.18$
& $0.466 \pm 0.039$ \\

\textbf{Nash-MARL}
& $1.0580 \pm 0.0305$
& $18.71 \pm 0.80$
& $12.25 \pm 1.17$
& $0.458 \pm 0.025$ \\

AADO
& $1.1138 \pm 0.0021$
& $20.04 \pm 0.01$
& $11.20 \pm 0.16$
& $0.449 \pm 0.037$ \\

Max-IBR
& $1.1176 \pm 0.0043$
& $20.10 \pm 0.09$
& $11.25 \pm 0.16$
& $0.454 \pm 0.035$ \\
\hline
\end{tabular}
\par\smallskip
{\footnotesize Results are reported as mean $\pm$
sample standard deviation across five seed means.}
\end{table*}
\subsection{Coordination under INC Resource Scarcity}
\label{subsec:equilibrium_scarcity}

\begin{figure}[t]
    \centering
    \includegraphics[width=\columnwidth,
    height=8cm,
    keepaspectratio]{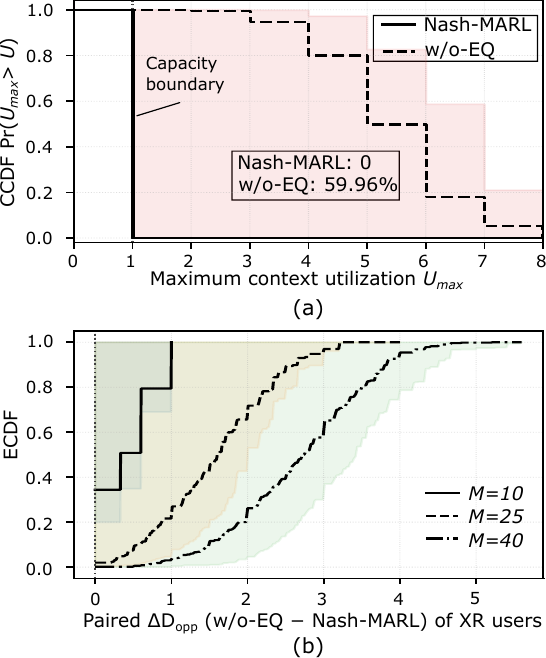}
    \caption{Resource scarcity: (a) maximum context utilization
at $(M,C_{\mathrm{ctx}})=(40,1)$; (b) paired opportunity-demand
difference $D_{\mathrm{opp}}^{\mathrm{w/o\text{-}EQ}}-
D_{\mathrm{opp}}^{\mathrm{Nash-MARL}}$ at $C_{\mathrm{ctx}}=1$.
Panel (b) uses $M\in\{10,25,40\}$. Lines are pointwise medians of five seed-level empirical
CCDFs/CDFs; shading shows the minimum--maximum range,
not confidence intervals. $U_{\max}=1$ is the capacity boundary.}
    \label{fig:equilibrium_tail}
\end{figure}

We consider identical context capacities
$G_k=C_{\mathrm{ctx}}$ at all programmable nodes.
The uncoordinated w/o-EQ variant retains Nash-MARL's
UL profiles but independently minimizes private
entity costs, ignoring shared context contention.
At $(M,C_{\mathrm{ctx}})=(40,1)$, Nash-MARL has no
observed context overload, whereas w/o-EQ overloads
contexts in $59.96\%$ of slots on average across
seeds (Fig.~\ref{fig:equilibrium_tail}).
The opportunity-demand gap also increases with
user load at $C_{\mathrm{ctx}}=1$.
Greedy admission can also produce capacity-feasible
assignments, while equilibrium coordination
additionally provides unilateral stability
under the game costs.

\subsection{UL--DL Timing and Coordination Ablation}
\label{subsec:async_value}

\subsubsection{Value of post-UL information}
We compare asynchronous and synchronous-hybrid controllers
at DL payload factors $\alpha_d\in\{0.5,1,2\}$ using five
seeds and 500 matched slots per seed and setting, separately
from the nominal 5,000-slot evaluation. The synchronous
learned DL decision uses pre-UL observations; the asynchronous
decision uses realized post-UL state. Both retain common
physical execution and protection using post-UL quantities.
For seed-level mean cost $\bar C_{a,s}$, define
\begin{equation}
\begin{aligned}
G_{\mathrm{PI},s}(\alpha_d)
&=100\frac{\bar C_{\mathrm{Sync},s}(\alpha_d)
-\bar C_{\mathrm{Async},s}(\alpha_d)}
{\bar C_{\mathrm{Sync},s}(\alpha_d)},\\
\widehat G_{\mathrm{PI}}(\alpha_d)
&=\frac15\sum_{s=1}^5G_{\mathrm{PI},s}(\alpha_d).
\end{aligned}
\label{eq:gpi}
\end{equation}
The tested settings with a positive cost benefit is
\begin{equation}
\widehat{\mathcal R}_{V}^{95}
=\{\alpha_d\in\widehat{\mathcal F}_\epsilon:
\operatorname{LCB}_{95}[\widehat G_{\mathrm{PI}}(\alpha_d)]>0\},
\label{eq:post_ul_region}
\end{equation}
where $\widehat{\mathcal F}_\epsilon$ requires both controllers
to satisfy empirical reliability and physical constraints in
every seed. The remaining feasible and infeasible tested settings
are $\mathcal R_I$ and $\mathcal R_F$, respectively.

\begin{figure*}[!t]
\centering
\includegraphics[width=0.8\textwidth,
    height=5cm,
    keepaspectratio]
{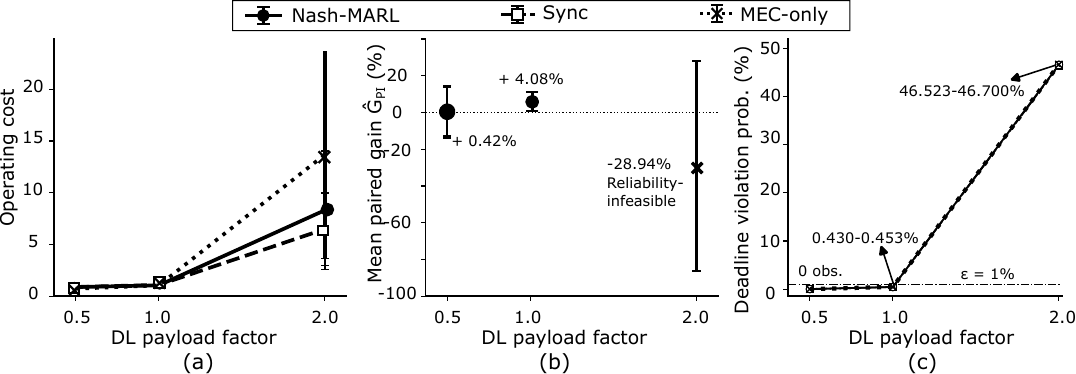}
\caption{Effect of DL payload variation on
(a) mean operating cost,
(b) mean paired cost gain with unadjusted pointwise
95\% CIs, and (c) empirical deadline violations.
Results use five seeds and 500 matched slots per
seed and setting. At a DL payload factor of 2, all controllers
violate the empirical reliability requirement.}
\label{fig:async_value}
\end{figure*}

In Fig.~\ref{fig:async_value}, the mean cost gain at
$\alpha_d=0.5$ is 0.42\%
(95\% CI: $[-13.40\%,14.25\%]$).
At $\alpha_d=1$, the gain is 4.08\%
($[0.38\%,7.77\%]$), and all controllers satisfy
the empirical reliability requirement.
At $\alpha_d=2$, the violation probability exceeds
46\% for all three policies. The corresponding
cost gain of $-28.94\%$ therefore does not
establish superior performance under the
reliability constraint. The results do not
establish a monotonic relationship between
DL payload size and the benefit of post-UL
information.

\subsubsection{Timing and Coordination Effects}
\label{subsec:timing_coordination_ablation}

Table~\ref{tab:four_controller_heldout} compares four
independently trained controllers over five seeds and
5,000 matched slots per seed. Async-Greedy achieves the
lowest mean operating cost and E2E latency, while
Nash-MARL consumes the least DL energy. All four
controllers meet the empirical reliability requirement
in every seed.

The paired cost difference between Nash-MARL and Sync-EQ
is $-0.0449$ ($p_{\mathrm{Holm}}=0.137$), and that between
Nash-MARL and Async-Greedy is 0.0190
(95\% CI: $[-0.0246,0.0625]$). Neither difference is
statistically significant. Unlike \eqref{eq:gpi}, we compare absolute cost differences
here. Greedy coordination also satisfies the context capacity
constraints, but at equilibrium no entity can decrease its
game cost by changing its placement alone. This may be
important when entities revise their processing requests
independently.

\begin{table}[!t]
\centering
\caption{Performance Comparison of Timing and
Coordination Variants}
\label{tab:four_controller_heldout}
\footnotesize
\setlength{\tabcolsep}{3pt}
\renewcommand{\arraystretch}{1.15}

\begin{tabular}{lrrrr}
\hline
\textbf{Controller} &
$\overline C^{\mathrm{op}}$ &
$T^{\mathrm{e2e}}$ &
$E^d$ &
$\widehat P_{\mathrm{viol}}$ \\
& & (ms) & (mJ) & (\%) \\
\hline
Nash-MARL    & 1.0580 & 18.710 & 12.253 & 0.4583 \\
Sync-EQ      & 1.1029 & 18.990 & 15.340 & 0.4523 \\
Async-Greedy & 1.0390 & 18.286 & 12.470 & 0.4540 \\
Sync-Greedy  & 1.1059 & 19.026 & 15.459 & 0.4453 \\
\hline
\end{tabular}
\end{table}

\subsection{Reliability under Resource and Load Variation}
\label{subsec:reliability_frontier}

For a given upstream execution, increasing the BS
power budget from 15 to 45~W reduces required-power
pressure from 0.713 to 0.272, increases the protectable
fraction from 0.974 to 0.999, and reduces the empirical
violation probability of Nash-MARL from $2.65\%$ to
$0.09\%$ (Table~\ref{tab:dl_reliability}).
The reliability requirement is met empirically at
30 and 45~W. Removing $G_{\mathrm{CONT}}$ alone has
little effect on deadline violations, whereas removing
both $P_{\mathrm{REL}}$ and $G_{\mathrm{CONT}}$
substantially increases them. These results show
the contribution of the two mechanisms collectively
but do not isolate the effect of $P_{\mathrm{REL}}$.

\begin{table}[!t]
\centering
\caption{DL Power Budget and Empirical Deadline Reliability}
\label{tab:dl_reliability}
\renewcommand{\arraystretch}{1.12}
\setlength{\tabcolsep}{2.6pt}
\scriptsize
\begin{tabular}{cccccc}
\hline
$P_{\rm BS}^{\max}$ &
$\rho_{\rm req}$ &
$\phi_{\rm prot}$ &
\multicolumn{3}{c}{$\widehat P_{\rm viol}$ (\%)}\\
\cline{4-6}
(W) & & & Nash-MARL & w/o $G_{\rm CONT}$ &
w/o both\\
\hline
15 & 0.713 & 0.974 & 2.65 & 2.63 & 45.10\\
30 & 0.395 & 0.996 & 0.42 & 0.41 & 35.60\\
45 & 0.272 & 0.999 & 0.09 & 0.09 & 31.20\\
\hline
\end{tabular}
\par\smallskip
{\scriptsize ``w/o both'' removes
$P_{\rm REL}$ and $G_{\rm CONT}$ jointly.}
\end{table}

\subsubsection{Load-dependent behavior}
\label{subsec:load_scalability}

Under fixed resources, the empirical violation
probability remains below $\epsilon=0.01$ through
the tested load of $M=10$. The reliability
requirement is first violated at $M=15$ under
the evaluated resource configuration.

We define the relative operating-cost gain of
Nash-MARL over MEC-only as
\begin{equation}
G_{\mathrm{E2E}}^{\mathrm{Nash/MEC}}
=100\frac{
\overline C_{\mathrm{MEC}}^{\mathrm{op}}
-\overline C_{\mathrm{Nash}}^{\mathrm{op}}
}{
\overline C_{\mathrm{MEC}}^{\mathrm{op}}
},
\label{eq:load_cost_gain}
\end{equation}
where $\overline C^{\mathrm{op}}$ denotes the mean
operating cost.

\begin{figure*}[t]
\centering
\includegraphics[width=0.8\textwidth,
    height=5cm,
    keepaspectratio]
{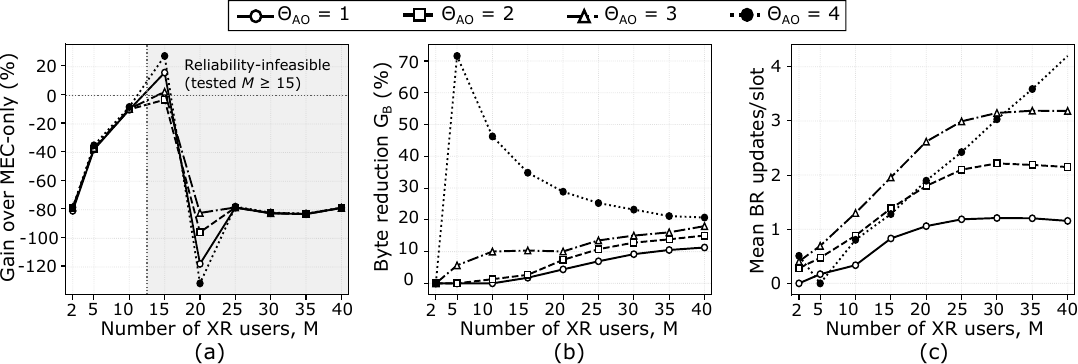}
\caption{Effect of user load under fixed resources:
(a) relative operating-cost gain of Nash-MARL over
MEC-only, (b) byte-hop reduction, and (c) mean BR
updates per slot. Shading in (a) identifies the
reliability-infeasible tested loads ($M\geq15$).
The vertical line separates the tested operating
conditions.}
\label{fig:load_scalability}
\end{figure*}

As shown in Fig.~\ref{fig:load_scalability},
the gain becomes positive at $M=15$ but deteriorates
at higher loads. These results correspond to
reliability-infeasible settings.

For $\Theta_{\mathrm{AO}}=4$, byte-hop reduction
peaks at $M=5$ and subsequently decreases, whereas
lower-opportunity settings exhibit a more gradual
increase. The mean number of BR updates per slot
generally increases with user load and aggregation
opportunities. Thus, additional shared-state
opportunities do not necessarily improve operating
cost or reliability under fixed resources.

\subsection{Counterfactual Evaluation of Orchestration Components}
\label{subsec:counterfactual}

We examine the contribution of individual components
by modifying the trained Nash-MARL controller without
retraining. MAX-P replaces learned UL requests with
the highest admissible profiles. GREEDY replaces
equilibrium coordination with capacity-feasible greedy
coordination, while allowing reconciliation and DL
execution to respond. GREEDY-F additionally retains
the UL profiles executed by Nash-MARL and protected
set $S_t^0$.
The trained DL policy uses the post-UL state
of each variant.

All paired cost CIs include zero
(Table~\ref{tab:gate7j_counterfactual}), and all
variants meet the empirical nominal reliability
requirement.

\begin{table}[!t]
\centering
\caption{Paired Operating-Cost Differences Relative to Nash-MARL}
\label{tab:gate7j_counterfactual}
\setlength{\tabcolsep}{3pt}
\renewcommand{\arraystretch}{1.08}
\footnotesize
\begin{tabular}{lcc}
\hline
\textbf{Alternative} &
$\Delta\bar C^{\mathrm{op}}$ &
\textbf{95\% CI} \\
\hline
MAX-P & $+0.00240$ & $[-0.00328,\;0.00808]$ \\
GREEDY & $+0.00565$ & $[-0.01278,\;0.02407]$ \\
GREEDY-F & $-0.00100$ & $[-0.00219,\;0.00020]$ \\
\hline
\end{tabular}
\par\smallskip
{\footnotesize Unadjusted 95\% CIs use five paired seed
means with 5,000 matched slots per seed. Positive
differences favor Nash-MARL.}
\end{table}

\begin{figure}[!tbp]
\centering
\includegraphics[width=0.9\columnwidth,
    height=4cm,
    keepaspectratio]{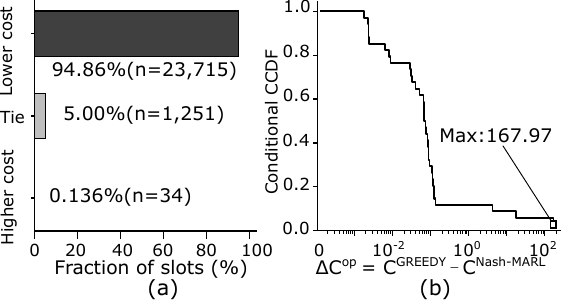}
\caption{Paired operating-cost comparison between
GREEDY and Nash-MARL: (a) frequencies of lower,
tied, and higher GREEDY costs and (b) conditional
CCDF of positive operating-cost differences,
$\Delta C^{\mathrm{op}}
=C_{\mathrm{GREEDY}}^{\mathrm{op}}
-C_{\mathrm{Nash\text{-}MARL}}^{\mathrm{op}}$.
Slot-level frequencies are descriptive; statistical
inference uses paired seed means.}
\label{fig:gate7j_aggregated_tail}
\end{figure}

Fig.~\ref{fig:gate7j_aggregated_tail} shows that GREEDY
achieves a lower operating cost in 94.86\% of matched
slots. However, rare large cost increases offset
these frequent gains in the mean. Changes in the
protected set can redistribute DL power and affect
the resulting operating cost. These observations
concern component interventions without retraining
and do not establish a corresponding effect for the
independently trained Async-Greedy controller.

\subsection{Learning Behavior}
\label{subsec:algorithmic_evidence}

\begin{figure}[!t]
\centering
\includegraphics[width=0.8\columnwidth,
    height=5cm,
    keepaspectratio]
{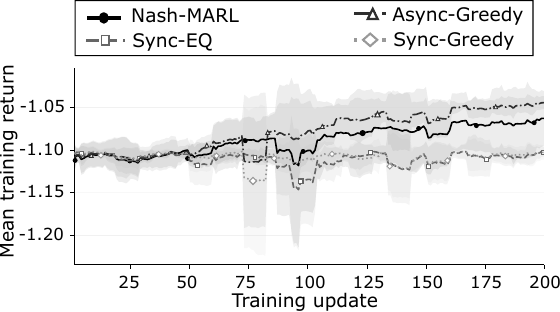}
\caption{Learning behavior of the four
timing--coordination variants. Returns are averaged
over a trailing window of 10 updates within each
seed. Lines and shaded regions denote the five-seed
mean and pointwise 95\% CIs, respectively.
Each controller uses 200 updates.}
\label{fig:gate7n_learning_ablation}
\end{figure}

Fig.~\ref{fig:gate7n_learning_ablation} compares the
learning behavior of the four controllers in
Table~\ref{tab:four_controller_heldout}.
The reported return is the rollout mean of
$r_t^u+r_t^d=-C_t^{\mathrm{op}}$, with the reliability
adjustment included separately in the PPO targets.

Both asynchronous controllers attain higher mean
returns towards the end of training than their
synchronous counterparts. Async-Greedy attains the
highest observed return, consistent with its lower
mean operating cost in the held-out evaluation.
These observations suggest that the benefit of
post-UL information is not limited to equilibrium
coordination.

Asynchronous control allows DL decisions to account
for the outcome of upstream execution, whereas
equilibrium coordination provides unilateral
stability and conditional context feasibility.
These properties do not necessarily translate
into higher returns. The learning curves alone
do not establish statistical superiority or
differences in sample efficiency.

\section{Related Work}
\label{sec:related}

\textit{Programmable in-network processing.}
Several studies have examined how programmable networks
can support distributed computation. SwitchML
\cite{Sapio2021SwitchML} uses in-network aggregation
to accelerate distributed learning, while ATP
\cite{Lao2021ATP} extends aggregation to multi-tenant
environments. NetRPC~\cite{Zhao2023NetRPC} supports
network computation through remote procedure calls,
and SwiSh~\cite{Zeno2022SwiSh} provides abstractions
for distributed switch state. Studies on SmartNICs
have also examined processing capabilities and resource
limitations
\cite{Kfoury2024SmartNICSurvey,Wei2023SmartNICCharacterization}.
Related work on aggregation placement includes
PARING~\cite{Qiu2024PARING} and ARO~\cite{Luo2024ARO}
address aggregation placement and routing, while
HINA~\cite{Zhu2025HINA} investigates hierarchical
aggregation. Xing \emph{et al.}~\cite{Xing2026AIRP}
study how competing aggregation tasks can share
in-network resources.
We consider aggregation opportunities that arise
when users update the same XR entity. Our analysis
accounts for where these updates converge, whether
aggregation saves transmission time, and how entities
compete for programmable contexts.

\textit{XR communication and edge computing.}
Studies on collaborative perception have demonstrated
the benefits of exchanging observations among agents
\cite{Wang2020V2VNet,Hu2022Where2comm,Xu2022V2XViT}.
For wireless XR services, Yu \emph{et al.}
\cite{Yu2023AAHC} introduce asynchronous learning
for UL and DL resource decisions, while Zhao
\emph{et al.}~\cite{Zhao2024HumanCentric}
consider human-centric resource allocation.
Cooperative VR rendering and joint communication
and computing resource allocation have also been
investigated
\cite{Liu2025CooperativeVR,Feng2025Metaverse}.
In our setting, the workload at the edge depends
on the outcome of INC processing. We therefore
consider DL resource allocation after the INC
and edge processing stages, when the remaining
delivery time is known.

\textit{Game-theoretic coordination and learning.}
Our coordination mechanism relates to congestion
and exact-potential games
\cite{Rosenthal1973,MondererShapley1996}.
We apply marginal-contribution cost sharing
\cite{Marden2013DWG,Gopalakrishnan2014CostSharing}
to shared entities competing for programmable resources.
MARL has been studied for distributed edge-resource
allocation~\cite{Chen2024EdgeMARL}, while multi-agent
actor--critic and cooperative policy optimization
provide established learning methods
\cite{Lowe2017MADDPG,Yu2022MAPPO}.
Action shielding~\cite{Alshiekh2018Shielding}
provides a precedent for separating learned actions
from their execution.
We use equilibrium coordination and closed-form
edge allocation to reduce the decisions handled by
MARL. Our contribution concerns their application
to shared-state INC--edge orchestration; we do not
introduce a new general-purpose learning algorithm
or claim global optimality.

\section{Conclusion}
\label{sec:conclusion}

We have considered the joint orchestration of INC and edge
resources in multi-user XR systems with shared-entity updates.
We derived the conditions under which aggregation reduces
network-stage latency and showed that sequential strict
better responses converge to an equilibrium. We established
a sufficient penalty condition for context feasibility and
obtained the optimal edge allocation in closed form for
given upstream execution. We used asynchronous MARL to
account for the effects of INC execution on the edge
workload and the remaining time for DL delivery. Our numerical results showed that greater traffic reduction
does not necessarily lead to lower operating cost. Although
equilibrium and capacity-feasible greedy coordination provide
distinct coordination properties, we found no statistically
significant difference in their operating costs. Compared
with MEC-only, the proposed approach reduces DL energy
consumption at the expense of higher mean E2E latency.
An interesting direction for future work is to investigate
whether unilateral equilibrium stability can be exploited
when shared-entity updates arrive at different times and
processing requests change under limited programmable
resources and service deadlines.

\section*{Acknowledgment}
ChatGPT (OpenAI) assisted with literature discovery, software implementation, and mathematical and experimental auditing. All numerical results were obtained from executed
simulation programs. The authors take full responsibility
for the scientific contributions and reported findings.

\bibliographystyle{IEEEtran}
\bibliography{main}
\raggedbottom

\begin{IEEEbiography}[{\includegraphics[width=1in,height=1.25in,clip,keepaspectratio]{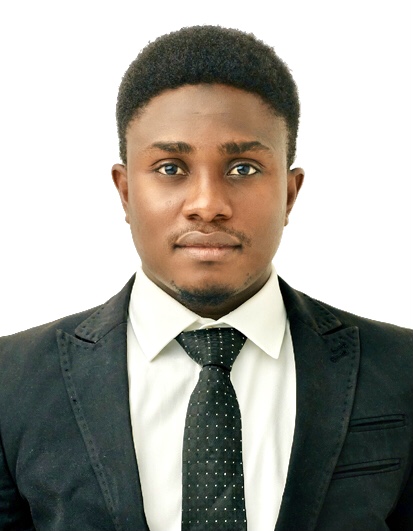}}]{Ibrahim Aliyu}
(Member, IEEE) received the B.Eng. and M.Eng. degrees in computer engineering from the Federal University of Technology, Minna, Nigeria, in 2014 and 2018, respectively, and the Ph.D. degree in computer science and engineering from Chonnam National University, Republic of Korea, in 2022. He is currently a Researcher with the Intelligent Innovation G5-AICT Research Center, Chonnam National University, Gwangju, Republic of Korea. His research interests include distributed computing, in-network and edge computing, network digital twins and secure and resilient AI-enabled networked systems.
\end{IEEEbiography}

\vspace{-10mm}

\begin{IEEEbiography}[{\includegraphics[width=1in,height=1.25in,clip,keepaspectratio]{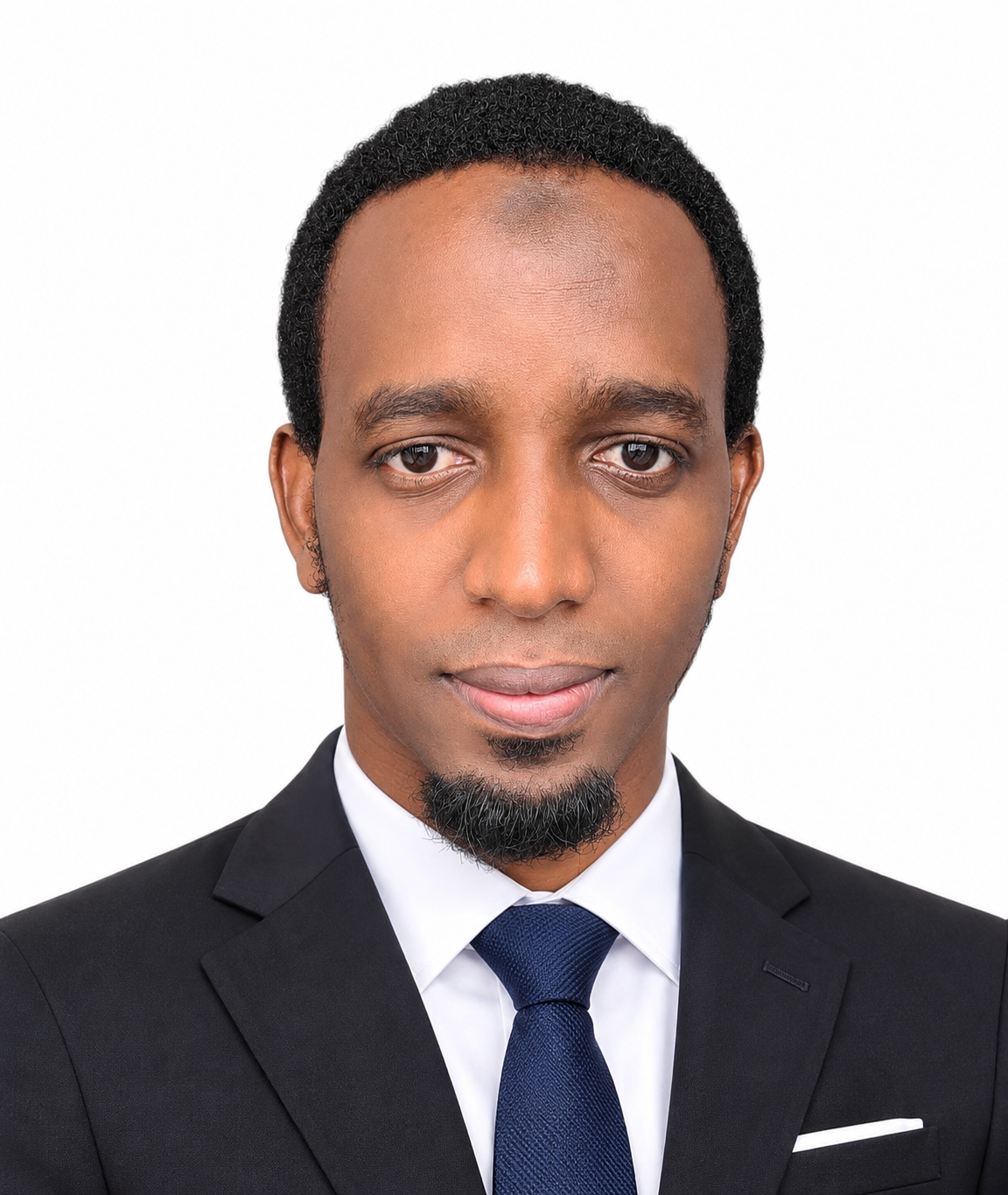}}]{Abubakar Isah}
received the bachelor’s degree from the Department of Computer Science, Kano University of Science and Technology Wudil, Nigeria in 2013, and the M.S. degree from the Department of Computer Engineering, Jodhpur National University, India in 2016. He is pursuing his Ph.D. at the Department of Intelligent Electronic and Computer Engineering from Chonnam National University, South Korea. His research interests include 5G core networks Classification, Graph Neural Networks, and Knowledge Graph..
\end{IEEEbiography}
\vspace{-10mm}
\begin{IEEEbiography}[{\includegraphics[width=1in,height=1.25in,clip,keepaspectratio]{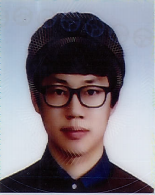}}]{Seungmin Oh}
received the bachelor's degree in digital contents from Korea
Nazarene University in 2019 and the M.S. degree in ICT convergence
system engineering from Chonnam National University in 2021.
Since 2021, he has pursued the Ph.D. degree in ICT convergence
system engineering at Chonnam National University. His research
interests include deep learning, machine learning, and computer
vision.
\end{IEEEbiography}
\vspace{-10mm}

\begin{IEEEbiography}[{\includegraphics[width=1in,height=1.25in,clip,keepaspectratio]{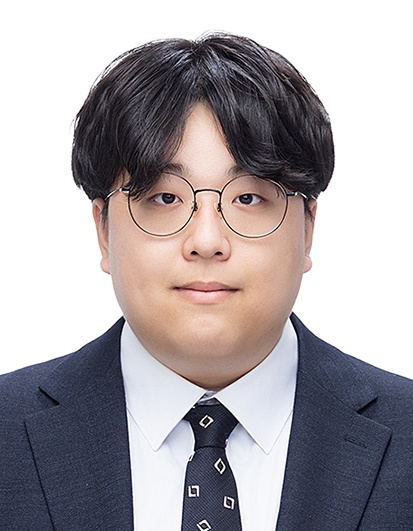}}]{Sangwon Oh}
is a Ph.D. student at Chonnam National University. His research
interests include generative models, networking, the metaverse,
and artificial intelligence. He studies diffusion-based time-series
generation and augmentation, AI frameworks connecting real and
virtual networks, and structural analysis of network metrics for
next-generation communication systems.
\end{IEEEbiography}

\vspace{-10mm}

\begin{IEEEbiography}[{\includegraphics[width=1in,height=1.25in,clip,keepaspectratio]{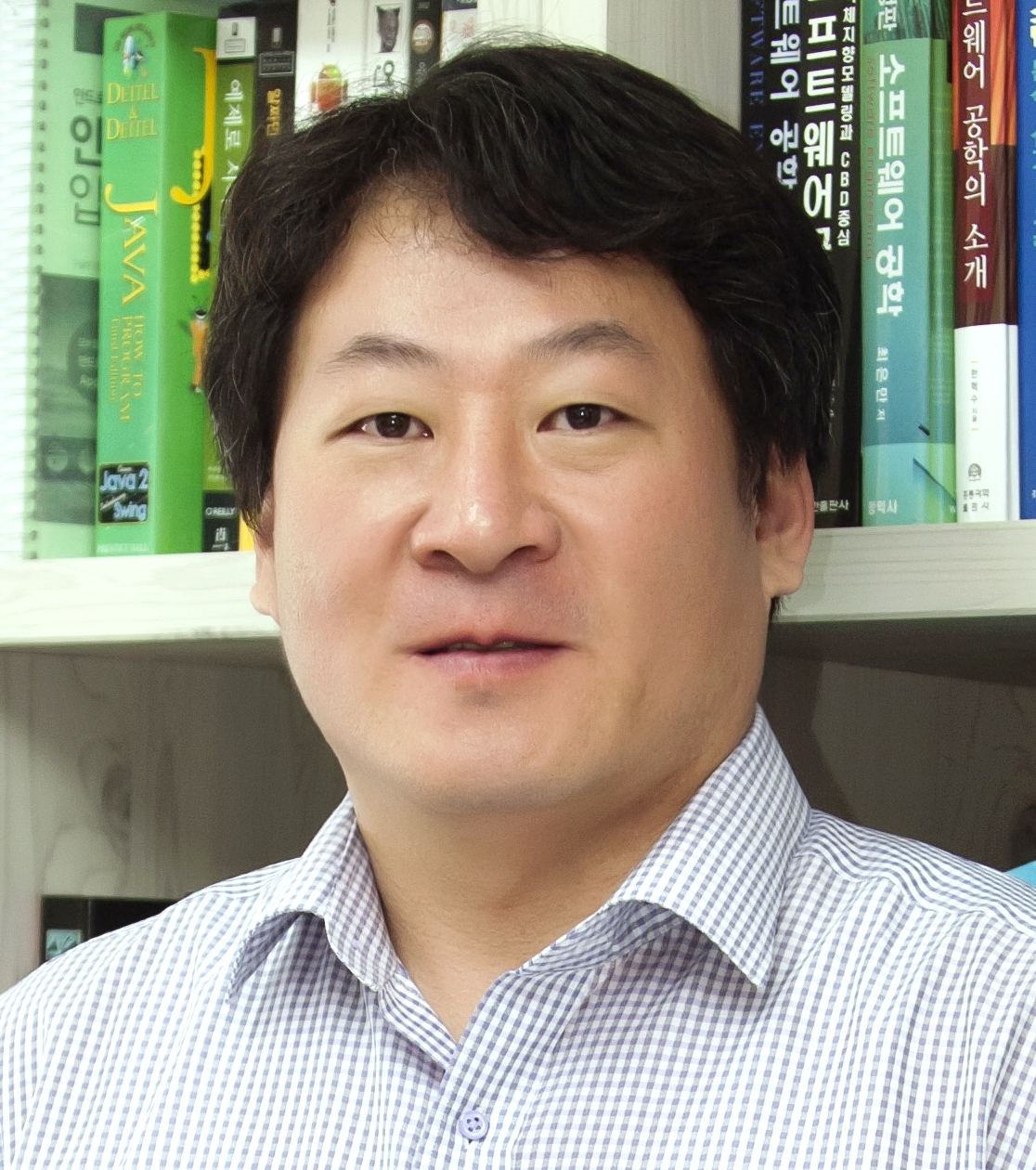}}]{Jinsul Kim}
(Member, IEEE) received the B.S. degree in computer science from the
University of Utah in 1998 and the M.S. and Ph.D. degrees in digital
media engineering from KAIST in 2004 and 2008. He was a researcher at ETRI
(2004--2009) and a professor at Korea Nazarene University (2009--2011). He is a
professor at Chonnam National University, director of G5-AICT, and
co-research director of Korea University's AI Innovation Hub R\&D
Project. He participates in national research and standardization
and serves on Korea's ITU-T SG13 delegation.
\end{IEEEbiography}

\par\vfill

\end{document}